# Thermal Origin of Tumor Treating Fields-Associated Proliferation Inhibition in an In Vitro U87MG Model

Burak Altun, Aracelys García-Moreno, Leslie Vallet, Ferran Camps, Masoud Hosseinidoost, and Antoni Ivorra[*], *Member, IEEE*

***Abstract— Objective:* This study aimed to determine whether the reduction in U87MG proliferation observed during Tumor Treating Fields (TTFields) delivery under uniform field exposure conditions is caused by the electric field itself or by the associated Joule heating. *Methods*: U87MG cells were seeded and cultured for 24 h before 48 h of TTFields or thermal exposure under various conditions. Field magnitudes up to 3.27 V/cm were tested, with conditions varying in heat dissipation, temperature control, and frequency (100 kHz–2 MHz). Cell proliferation was quantified by comparing 24 h and 72 h cell counts. Computational simulations characterized the corresponding electric-field and temperature distributions. *Results*: 200 kHz TTFields at 1–3 V/cm did not inhibit proliferation under enhanced heat dissipation, whereas 3 V/cm lowered proliferation to 91.9% under reduced heat dissipation. Relative to the paired control at 37 °C, 200 kHz TTFields at 3.27 V/cm reduced proliferation to 89.5% under non-clamped thermal conditions, compared with 99.6% when the temperature was clamped at 37 °C. Proliferation progressively decreased with increasing field-free temperature, with a statistically detectable reduction at 38.5 °C. Proliferation remained similar from 100 kHz to 2 MHz. Simulations showed a highly uniform electric field and that identical electrical exposures reached different stabilized temperatures depending on heat dissipation. *Conclusion*: Under the tested conditions, the TTFields-associated antiproliferative response was thermal in origin. *Significance*: These findings identify Joule heating and the resulting thermal load as major determinants of *in vitro* TTFields responses and show that they must be explicitly considered in mechanistic interpretation.**

***Index Terms*—Alternating electric fields, electrothermal effects, glioblastoma, hyperthermia, Joule heating, tumor treating fields, U87MG cells.**

## I. Introduction

Glioblastoma (GBM) remains the most common and most aggressive primary malignant brain tumor in adults, and prognosis remains poor despite maximal multimodal treatment [1]–[4]. Tumor Treating Fields (TTFields) are a clinically validated, non-invasive treatment modality for GBM and are being investigated across a broader range of solid tumors [1]–[4]. TTFields are generally described as low-intensity (1–3 V/cm), intermediate-frequency alternating electric fields, most commonly in the 100–300 kHz range, although some studies describe a broader effective window extending to 500 kHz [2], [5]–[7].

The literature has largely framed TTFields as a field-mediated intervention [4], [8]–[10]. The classic explanation is that alternating fields interfere with mitosis and cytokinesis by perturbing polar intracellular structures, especially the mitotic spindle at the cleavage-furrow region [2], [6], [8]–[10]. Reported biological responses also include membrane permeabilization, calcium signaling, DNA damage and repair responses, autophagy, migration-related effects, and immune-related changes [4], [6], [8], [9], [11]. However, even recent reviews and experimental papers acknowledge that the mechanism of action is still not fully resolved [1], [4], [8], [11].

A key complication is that *in vitro* TTFields responses depend strongly on the exposure platform itself [9]–[14]. This platform dependence becomes more critical when considering the thermal consequences of TTFields delivery [7], [13], [15]–[17]. Studies focused on engineering and dosimetry aspects treat thermal safety as a central challenge of TTFields therapy, emphasizing Joule heating, coupled electrothermal modeling, and the need to manage temperature during prolonged application [7], [15]–[17]. As alternating currents flow through resistive materials, Joule heating occurs because electrical energy is dissipated as heat, with the heating rate scaling with electrical conductivity and the square of the local electric field [7]. *In vivo*, part of this heat can be dissipated by perfusion and tissue-level heat transfer, whereas *in vitro* systems lack those physiological cooling mechanisms [7], [15], [17].

Recent work has examined whether heating influences the response of tumor cells to TTFields. Cao *et al.* described the intrinsic mild hyperthermia (iMH), generated during TTFields due to Joule heating, and stated that its biological contribution remains insufficiently clarified [18]. In their electrothermal decoupling study, the combined electrothermal condition produced a synergistic anti-tumor effect exceeding the additive effects of the isolated electrical and thermal modalities, leading

This work was funded by MICIU/AEI/10.13039/501100011033 and by ERDF, EU under grant PID2023-149699OB-I00.

B. Altun, A. García-Moreno, L. Vallet, F. Camps, M. Hosseinidoost, and Antoni Ivorra are with Universitat Pompeu Fabra, Barcelona, Spain. *A. Ivorra is also with the Serra Hunter Fellow Programme, Barcelona, Spain (correspondence e-mail: antoni.ivorra@upf.edu).

the authors to interpret iMH as a therapeutic sensitizer rather than a side effect [18].

Mild hyperthermia itself can alter cancer cell proliferation and viability [19], [20]. Kalamida *et al.* showed that U87MG cells, a human glioblastoma cell line, are highly sensitive to fever-range hyperthermia, with a marked reduction in growth, strong caspase-9 induction, and reduced viability at 40 °C exposure [19]. Other recent work likewise supports that prolonged mild hyperthermia can reduce viability in GBM models while remaining below the more overtly damaging temperature range associated with standard hyperthermia [20]. In parallel, in addition to the above referred study where electrothermal synergy has been reported in a glioblastoma model [18], it has been reported that combining TTFields with externally applied hyperthermia produced synergistic effects in glioblastoma cells [21] and enhanced anticancer effects in pancreatic cancer cells [22]. Taken together, these observations suggest that the temperature ranges associated with TTFields-induced heating are biologically relevant and their mechanistic contribution cannot be assumed negligible, at least *in vitro* [18]–[22].

In a pilot study (not reported) using the *in vitro* setup described here, which is distinguished from previously reported setups by its ability to generate uniform electric fields, we observed that TTFields-induced proliferation inhibition in U87MG cells was highly dependent on the material on which the culture chamber rested inside the incubator. We hypothesized that these differences could arise from variations in the thermal properties of the materials beneath the culture chamber. Given the reported effects of temperature on TTFields efficacy, we therefore conducted the present study to determine whether the observed proliferation inhibition was primarily thermal, electric, or the result of a synergistic interaction.

# II. MATERIALS AND METHODS

## *A. Cell Culture and Experimental Preparation*

Human U87MG glioblastoma cells (ATCC HTB-14; American Type Culture Collection) were maintained in Dulbecco’s modified Eagle medium (DMEM; Thermo Fisher Scientific, cat. no. 11995073) supplemented with 10% fetal bovine serum (cat. no. A5670401) and 1% penicillin–streptomycin (cat. no. 10378016). Cells were cultured in Nunc flasks (cat. no. 156499) at 37 °C and 5% $CO_2$ and subcultured with trypsin (cat. no. 25300062) at approximately 70% confluence. Cultures were routinely confirmed to be mycoplasma negative.

For each experiment, $1.5 \times 10^4$ cells were seeded on Day 0 in an ibidi µ-Slide 1 Well chamber – with dimensions of 48.8 mm × 21.8 mm and a bottom thickness of 200 µm (ibidi, cat. no. 82106-90) – containing 3 mL of complete medium. Cells were allowed to attach for approximately 24 h before Day 1 imaging. Following image acquisition, the medium was replaced with 3 mL of fresh complete medium, and the corresponding electrical or temperature-controlled treatment was initiated. Treatments were applied for approximately 48 h, after which exposure was stopped and Day 3 images were acquired.

## *B. Experimental Platform*

### *1) Electrode-Integrated Culture Lid*

To apply uniform TTFields to the culture chambers, their lids were customized with supports to perpendicularly hold two platinum electrodes (15 mm × 15 mm × 0.5 mm) within the center of the chamber. The custom supports made of biocompatible resin (Surgical Guide; 3D printed with Form 3B+, Formlabs) were designed and integrated into the lid to ensure the electrodes were placed in parallel at a precise distance of 10 mm (Fig. 1(a)(i)).

The no-field conditions were defined as follows. The 0 V/cm sham condition used the same electrode-integrated lid as the TTFields conditions, but no voltage was applied. The Control condition contained neither an electrode-integrated lid nor an applied electric field.

### *2) Treatment Stage Configurations*

To reduce the risk of contamination during incubation, the culture chambers were placed inside a 245 mm square BioAssay dish (Corning, cat. no. 431111) that served as the treatment stage (Fig. 1(a)(ii)). To promote uniform thermal conditions along the bottom surfaces of the chambers, the dish was customized by replacing the dish bottom with a 235 mm × 2 mm square copper plate. Inserting or removing a 220 mm × 2 mm square plastic plate yielded plastic-bottom and copper-bottom configurations, subsequently termed the reduced and enhanced heat-dissipation configurations, respectively.

### *3) Peltier Thermal Control System*

Two incubator-compatible Peltier heating/cooling platforms were constructed. Each platform contained two epoxy-sealed Peltier modules between a copper base (170 mm × 110 mm × 5 mm) and two upper copper plates (52 mm × 25 mm × 5 mm), each supporting one culture chamber. A Pt-100 sensor (PTFC101A1G0, TE Connectivity) attached to the upper copper plate and an external temperature controller (1241058, RS Pro) monitored each upper plate and maintained the required setpoint.

## *C. TTFields Generation and Electrical Exposure*

Continuous sinusoidal alternating electric fields were generated using two dual-channel function generators (BK4053B, B&K Precision). Each active output channel of the function generators, with an output resistance of 50 Ω, was connected to the corresponding electrode pair through a 1 µF series capacitor. Before each experiment, the DC offset was adjusted while monitoring the waveform to center the applied sinusoidal voltage around 0 V. The series capacitor was included to block any residual DC component and prevent net DC current through the chamber. The opposing electrode geometry produced a spatially uniform electric field within the central electrode-bounded region used for imaging and proliferation analysis. The connection cables were routed through the rear access port of the incubator, allowing the function generators and oscilloscope to remain outside the incubator throughout exposure (Fig. 1(a)(ii)).

Voltage and current were monitored using a four-channel floating oscilloscope (RTH1004, Rohde & Schwarz). Voltage was measured using the oscilloscope voltage probes, whereas current was measured using a current probe (TCP2020, Tektronix). Voltage and current amplitudes were verified at the beginning and end of each exposure.

During the initial exposure period, a decrease in voltage accompanied by an increase in current was observed, indicating a change in chamber impedance resulting from the increase in medium conductivity with rising temperature. Thus, voltage and current were verified again approximately 1 h after treatment initiation, and the applied voltage was readjusted when necessary to restore the intended field amplitude.

All field strengths reported in this manuscript refer to the peak amplitude, $E_0$, of the sinusoidal electric field, which was calculated from the peak voltage measured across the electrode pair using the oscilloscope, $V_0$, and the interelectrode distance, $d$:

$$E_0 = \frac{V_0}{d} \tag{1}$$

Because the interelectrode distance was 1 cm, the numerical value of the measured peak voltage in volts corresponded directly to the peak electric-field amplitude in V/cm.

Electric fields were applied continuously for approximately 48 h. The frequencies, field amplitudes, condition definitions, and treatment-stage assignments for each experimental series are additionally provided for further clarity in Supplementary Methods S1, and representative photographs of the experimental hardware and configurations are shown in Supplementary Figs. S9–S13.

### *D. Specific Absorption Rate Estimation*

The specific absorption rate (SAR) was estimated from the electrical conductivity of the culture medium, the peak electric-field amplitude, and the medium density as

$$SAR = \frac{\sigma E_0^2}{2\rho} \tag{2}$$

where $\sigma$ is the electrical conductivity of the culture medium, $E_0$ is the peak electric-field amplitude, and $\rho$ is the medium density [23].

Calculations were performed assuming a conductivity of 1.5 S/m, consistent with the measurements in Supplementary Table S2, and a medium density of 1000 $kg/m^3$ [23]. The nominal SAR values corresponding to 1, 2, 3, and 3.27 V/cm were 7.5, 30.0, 67.5, and 80.2 W/kg, respectively.

### *E. Image Acquisition, Cell-Proliferation Quantification and Medium Volume Measurement*

Before cell seeding, reference lines were drawn on the exterior bottom surface of each culture chamber using its assigned electrode-integrated lid as a positional guide. These markings defined four reproducible phase-contrast imaging positions corresponding to the four edges of the electrode-defined region (Fig. 1(b)(i)). The same locations were imaged on Day 1, before treatment, and on Day 3, at approximately 48 h of treatment.

On Day 3, before medium removal and image acquisition, the remaining liquid-medium volume was measured using a graduated serological pipette, and medium loss was calculated relative to the initial 3 mL volume. Condensate on the inner surface of the chamber lid was not recovered. The reported medium loss values, therefore, represent evaporation-related loss from the liquid culture medium, including evaporated water that remained within the chamber as lid condensate. Because medium collection and pipette reading were performed manually, with small chamber-to-chamber differences in recovery, the practical measurement uncertainty was estimated at approximately 0.05 mL.

Before image acquisition, the culture medium was aspirated, and the cells were washed with phosphate-buffered saline. Phase-contrast images were acquired using an Olympus CKX53 microscope equipped with an EP50 camera and operated using EPview software. A 4× objective was used for all acquisitions. Each image covered an area of 3.24 mm × 2.43 mm (Fig. 1(b)(ii)).

Images were converted to 32-bit format, and contrast was enhanced in Fiji using identical settings across conditions. Cell segmentation was performed from TIFF images using Cellpose 4.0.6 with the *cpsam* model and GPU acceleration. The resulting masks were visually inspected, and rare, unambiguous segmentation errors were manually corrected before cell counts were extracted.

For each predefined imaging position $i$, growth was calculated as

$$G_i = \frac{N_{Day\ 3,i}}{N_{Day\ 1,i}} \tag{3}$$

where $G_i$ denotes the growth ratio, and $N_{Day\ 1,i}$ and $N_{Day\ 3,i}$ denote the cell counts obtained from the same imaging position on Days 1 and 3, respectively. Values obtained for the four imaging locations in a chamber were averaged to obtain one experiment-level mean growth value per chamber, which was then expressed as normalized proliferation relative to the corresponding matched control.

### *F. Computational Modeling*

A three-dimensional representation of the experimental setup was created in Fusion 360 (Autodesk) and imported into COMSOL Multiphysics 6.0 for finite-element modeling of the electric-field distribution and associated Joule heating. The model coupled the Electric Currents, Heat Transfer in Solids and Fluids, and Laminar Flow physics interfaces through the Electromagnetic Heating and Non-Isothermal Flow multiphysics couplings. Detailed geometry, boundary conditions, material properties, and sensitivity analyses are provided in Supplementary Methods S3, Supplementary Fig. S1, and Supplementary Tables S1 and S2.

### *G. Statistical Analysis*

Five independent replicates were performed for each proliferation experimental series. As said, the four predefined imaging locations were treated as technical sampling locations and were averaged before statistical analysis; they were not considered independent biological replicates

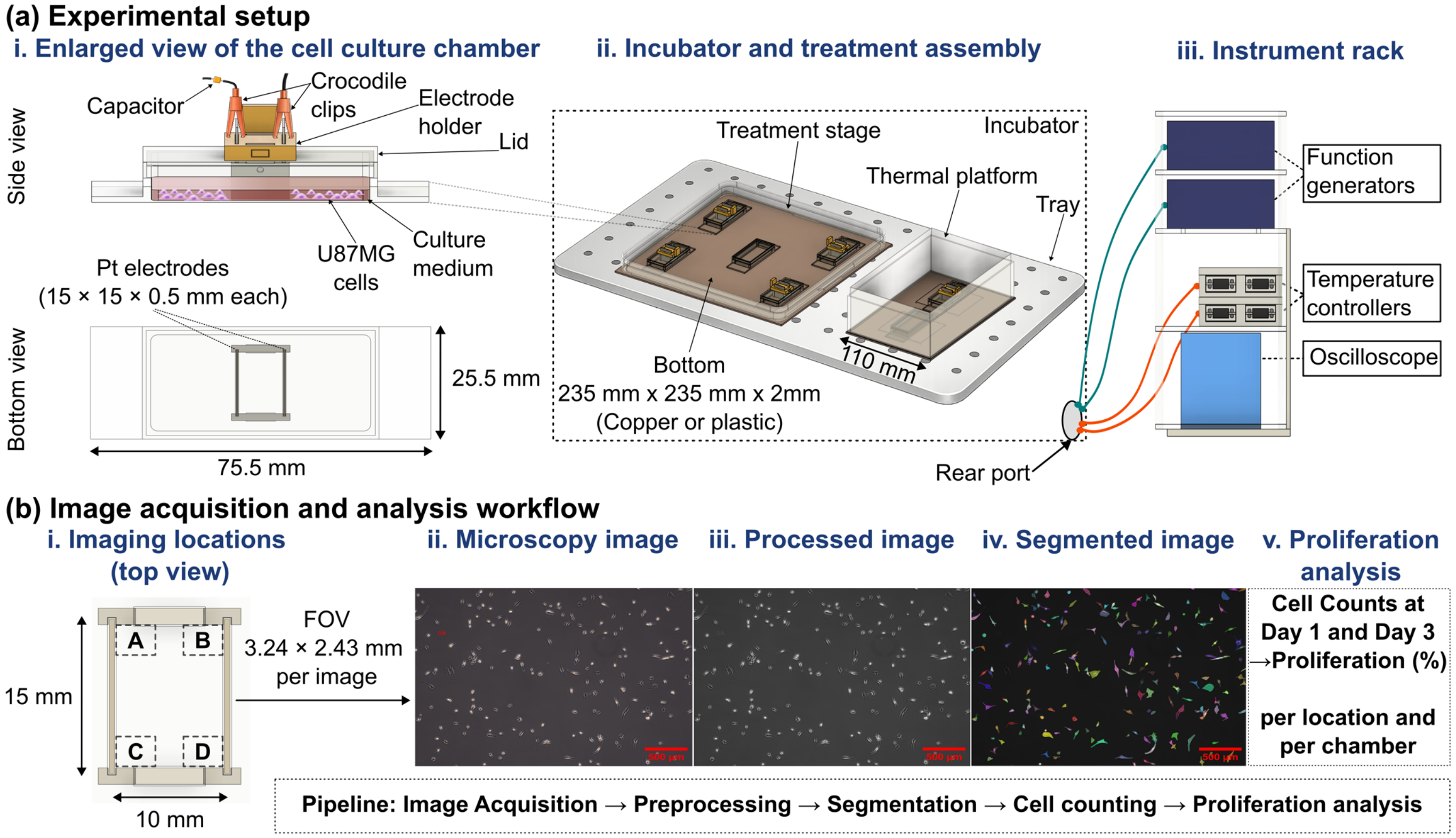

Fig. 1. Experimental setup and image-analysis workflow. (a) Experimental setup: (i) culture chamber with an electrode-integrated lid containing opposing electrodes separated by 10 mm and a 1 µF series DC-blocking capacitor; (ii) chamber positioned inside the 37 °C incubator on either the custom treatment stage or Peltier thermal platform; and (iii) external instrument rack containing two dual-channel function generators, an oscilloscope, and two temperature controllers. (b) Image-analysis workflow: (i) four fixed imaging locations (A–D) within the 10 mm × 15 mm electrode-bounded region; (ii) raw phase-contrast image; (iii) preprocessed image; (iv) Cellpose segmentation; and (v) proliferation analysis using paired Day 1 and Day 3 cell counts. Scale bars, 500 µm.

Statistical comparisons were performed using two-sided paired t-tests. Raw, unadjusted $p$-values were used, and $p < 0.05$ was considered statistically significant. Statistical significance was represented as $*p < 0.05$, $**p < 0.01$, and $***p < 0.001$. Data are presented as mean ± SD across five experiment-level values. Data-processing, normalization, software, and graphical-presentation details are provided in Supplementary Methods S2.

# III. Results

## *A. Field-Strength Experiments with Enhanced and Reduced Heat Dissipation*

First, growth for Control (i.e., chamber without electrodes), the 0 V/cm sham condition, and TTFields at 1, 2, and 3 V/cm were compared after 48 h exposure at 200 kHz using the two treatment-stage configurations. Under enhanced heat dissipation, normalized proliferation (i.e., growth normalized to that of Control) was 98.5 ± 5.3% at 0 V/cm, 100.2 ± 6.5% at 1 V/cm, 102.1 ± 10.2% at 2 V/cm, and 102.7 ± 8.9% at 3 V/cm (Fig. 2). No pairwise comparison was significant (all $p \geq 0.162$).

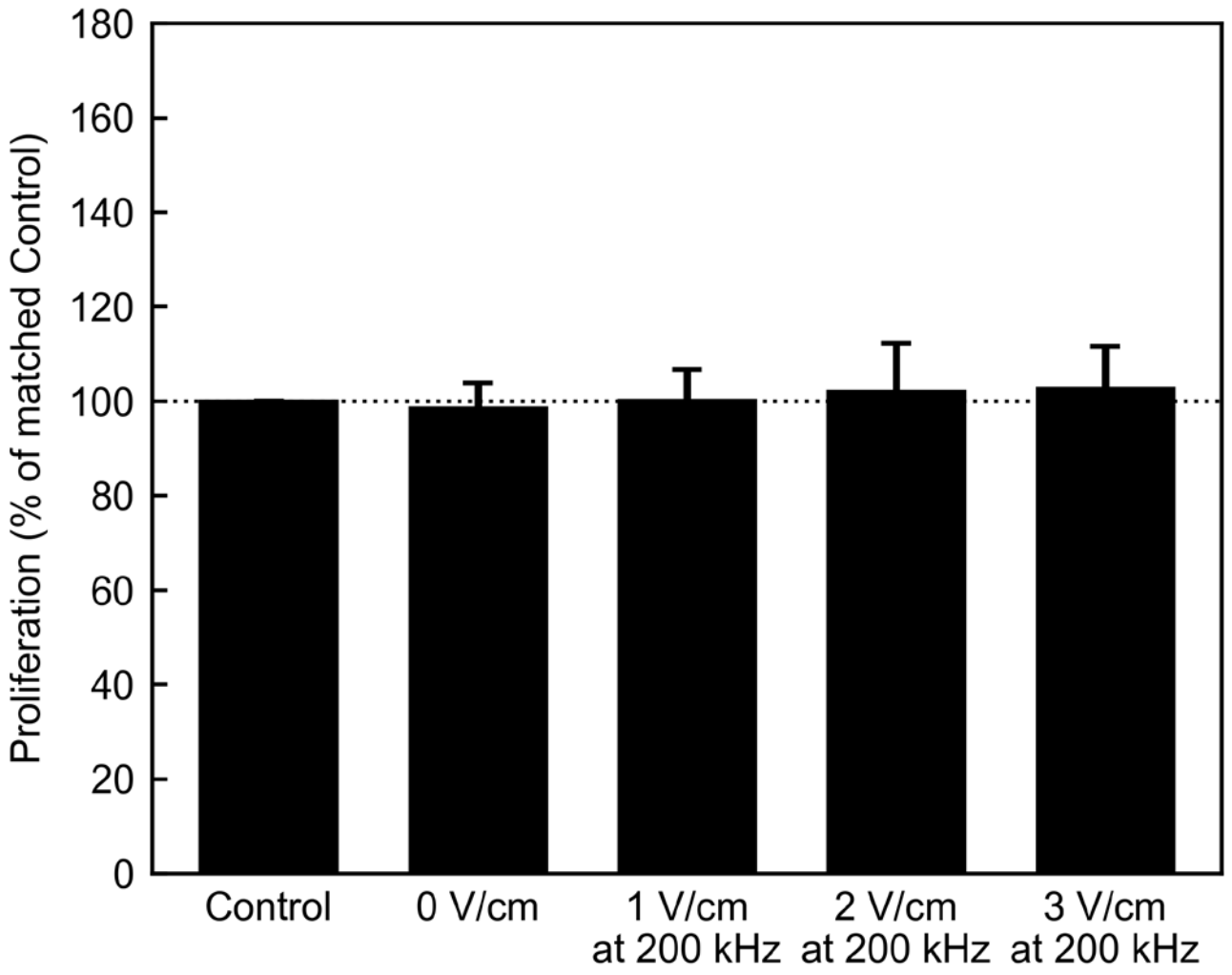

Fig. 2. Field-strength experiment using the enhanced heat-dissipation configuration (i.e., chamber on copper plate). U87MG proliferation was compared to that of Control after 48 h of 200 kHz TTFields delivery at 0 V/cm (sham), 1, 2, and 3 V/cm. No pairwise comparison was significant.

Under reduced heat dissipation, normalized proliferation remained near Control at 0 V/cm (99.9 ± 6.6%), 1 V/cm (99.8 ± 6.3%), and 2 V/cm (102.7 ± 9.0%), but decreased to 91.9 ± 5.6% at 3 V/cm (Fig. 3). Proliferation for the 3 V/cm condition was significantly lower than that of Control ($p = 0.0327$), 0 V/cm ($p = 0.00356$), 1 V/cm ($p = 0.00422$), and 2 V/cm ($p = 0.0145$).

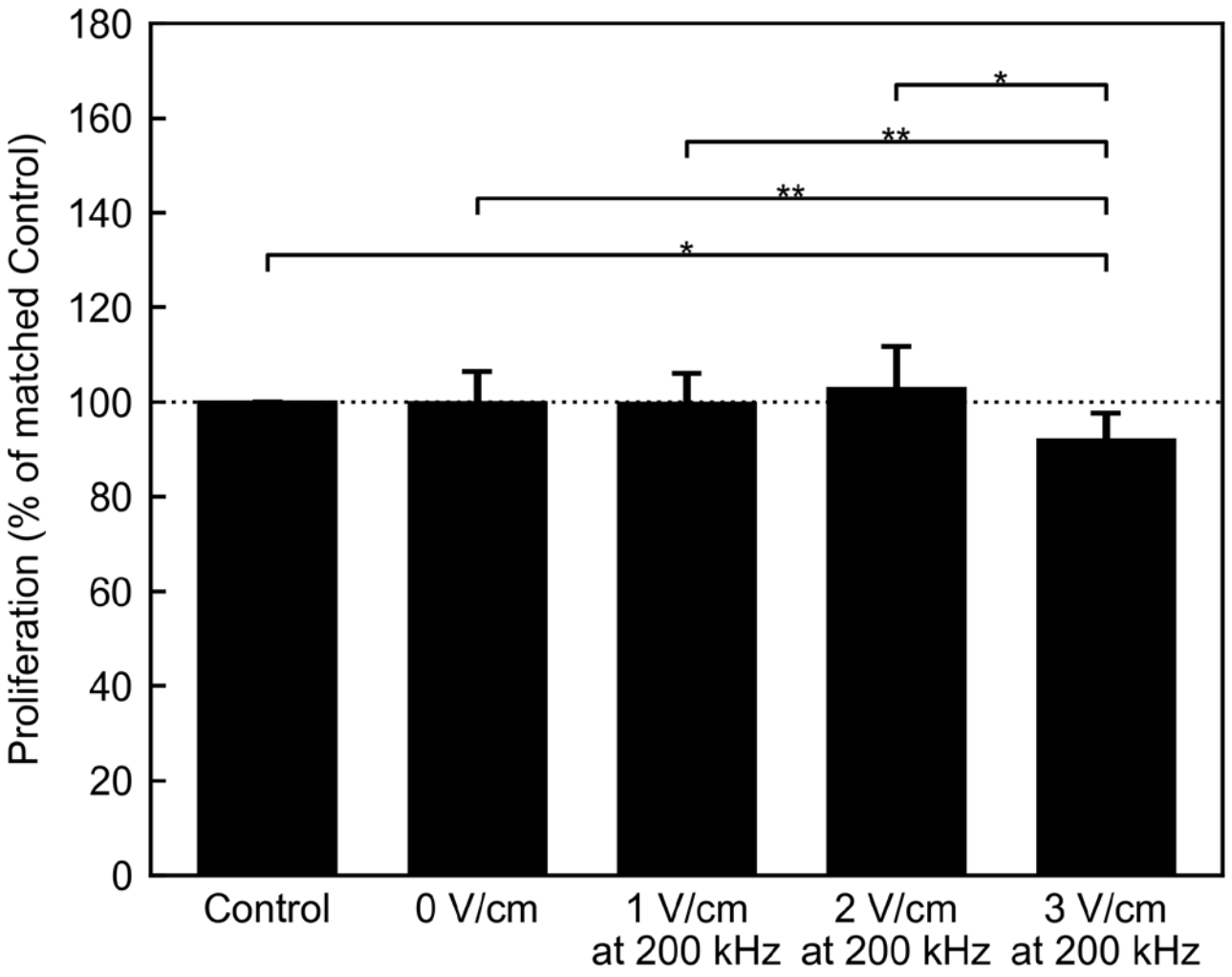

Fig. 3. Field-strength experiment using the reduced heat-dissipation configuration (i.e., chamber on plastic plate). U87MG proliferation was compared to that of Control after 48 h of 200 kHz TTFields delivery at 0 V/cm (sham), 1, 2, and 3 V/cm. Statistical annotations show the significant comparisons involving the 3 V/cm condition.

At 3 V/cm, Day 3 medium loss was comparable under enhanced and reduced heat dissipation, at 0.23 ± 0.10 and 0.25 ± 0.05 mL, respectively (Supplementary Table S3).

## *B. Five-Arm Experiment Separating Field and Thermal Effects*

This experiment compared TTFields without imposed temperature control at 3.27 V/cm and 200 kHz with the same exposure actively clamped at 37 °C, together with Control, 0 V/cm sham, and a Control clamped at 37 °C.

As shown in Fig. 4, the 0 V/cm sham condition remained comparable to Control, with normalized proliferation of 99.6 ± 2.5%. In contrast, non-clamped TTFields reduced proliferation to 84.8 ± 6.8% and were significantly lower than both Control and 0 V/cm.

When the same TTFields exposure was actively clamped at 37 °C, normalized proliferation was 94.3 ± 3.4%, whereas the Peltier-controlled Control at 37 °C showed a similar value of 94.6 ± 3.3%. No significant difference was detected between these two conditions. By contrast, non-clamped TTFields produced significantly lower proliferation than both temperature-clamped TTFields and Control at 37 °C.

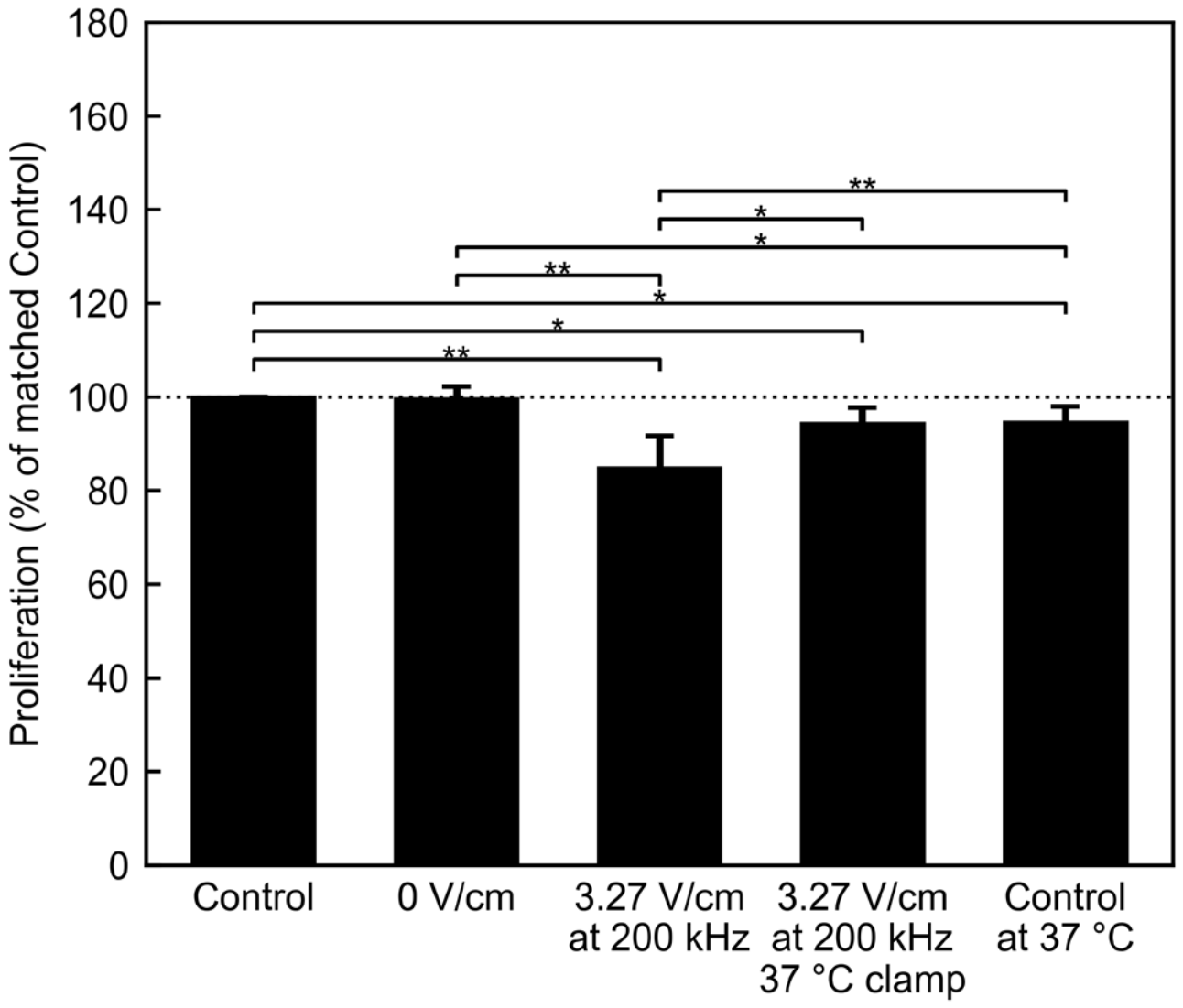

Fig. 4. Five-arm experiment combining the plastic-bottom, reduced heat-dissipation stage with a cooling Peltier-controlled stage. Control, 0 V/cm sham, and non-clamped TTFields at 3.27 V/cm and 200 kHz were evaluated on the reduced heat-dissipation stage, whereas temperature-clamped TTFields and Control at 37 °C were maintained on the cooling Peltier stage. U87MG proliferation was assessed after 48 h, and values were normalized to the matched incubator Control.

To compare the three conditions more directly testing thermal causality on a common reference, non-clamped TTFields, and temperature-clamped TTFields and Control at 37 °C were re-normalized to the latter condition. As shown in Fig. 5, proliferation under temperature-clamped TTFields was 99.6 ± 3.4% of the Control at 37 °C and did not differ significantly from this reference ($p = 0.818$). Non-clamped TTFields reduced proliferation to 89.5 ± 4.3% and were significantly lower than both Control at 37 °C ($p = 0.00529$) and temperature-clamped TTFields ($p = 0.0220$). Thus, the reduction observed during non-clamped TTFields exposure was absent under active temperature clamping at 37 °C.

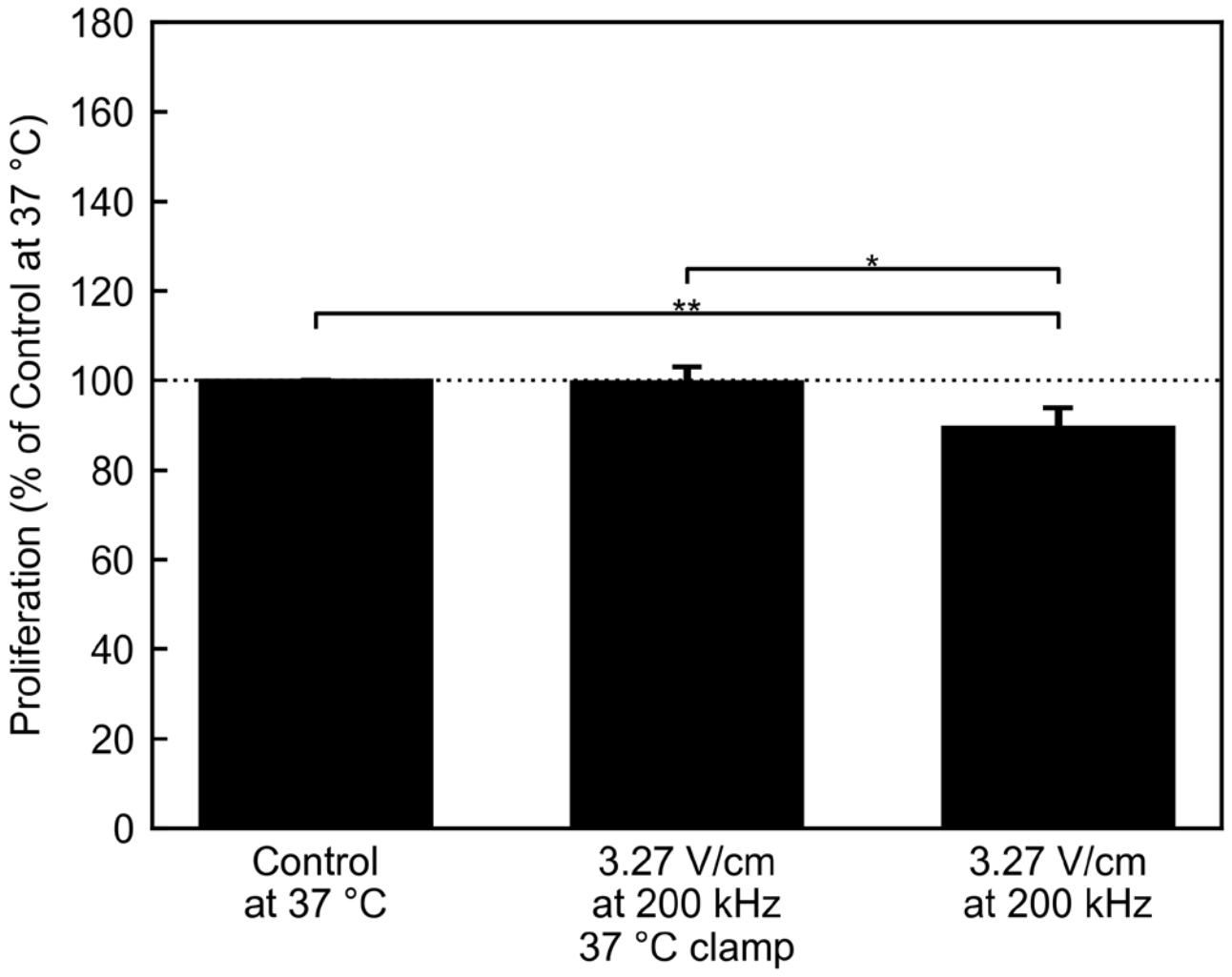

Fig. 5. Comparison after normalization to the Peltier-controlled Control at 37 °C. Non-clamped TTFields at 3.27 V/cm and 200 kHz were applied on the plastic-bottom, reduced heat-dissipation stage, whereas temperature-clamped TTFields and Control at 37 °C were maintained on the cooling Peltier stage.

Qualitative examination of the Day 3 images showed enlarged cells with increased nuclear or cytoplasmic granularity under non-clamped TTFields exposure. These changes were not apparent in the Control or temperature-clamped TTFields conditions (Supplementary Fig. S8).

Day 3 medium loss was highest under non-clamped TTFields, at 0.22 ± 0.08 mL, and ranged from 0.00 to 0.13 mL in the remaining conditions (Supplementary Table S3).

## *C. Computational simulations*

The simulated electric-field distribution at 3.27 V/cm and 200 kHz was remarkably uniform across the central electrode-bounded region (Fig. 6).

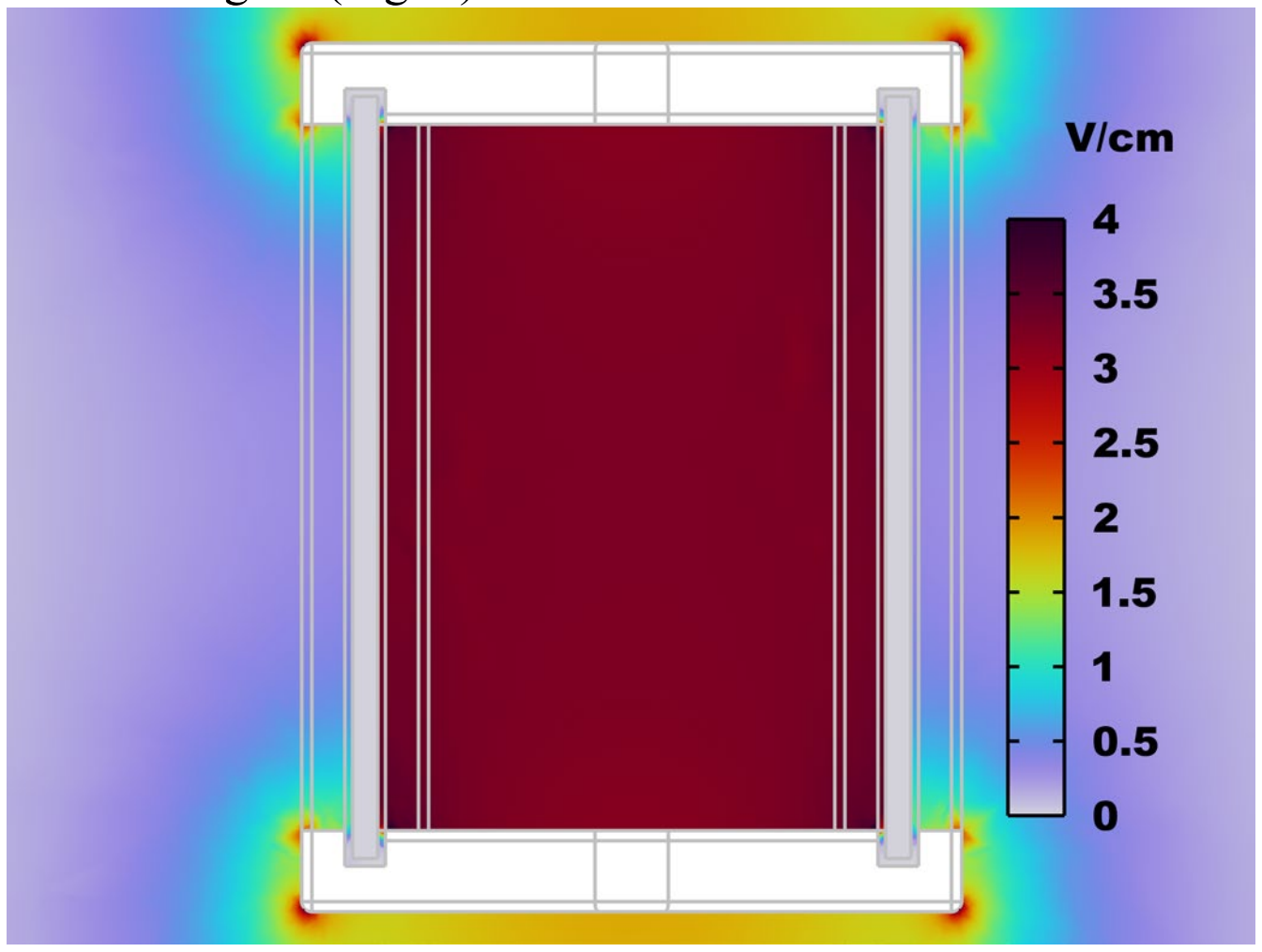

Fig. 6. Simulated electric-field distribution in the culture medium at 200 kHz for an average field magnitude of 3.27 V/cm between the electrodes. The top-view finite-element simulation shows a highly uniform electric-field distribution across the central electrode-bounded region, with localized field variations outside this region.

Simulated temperatures at the cell layer increased with field strength and were consistently higher under reduced than under enhanced heat dissipation (Fig. 7). The stabilized temperatures under reduced heat dissipation were approximately 37.59, 38.20, 39.17, and 39.47 °C at 1, 2, 3, and 3.27 V/cm, respectively, compared with 37.52, 37.77, 38.19, and 38.33 °C under enhanced heat dissipation. Thus, changing only the heat-dissipation configuration increased the stabilized temperature by approximately 0.07, 0.43, 0.98, and 1.14 °C at the corresponding field strengths. Notably, 2 V/cm under reduced heat dissipation and 3 V/cm under enhanced heat dissipation both stabilized at approximately 38.20 °C. At 3.27 V/cm, active clamping with a 37 °C setpoint limited the simulated temperature to approximately 37.85 °C, compared with 38.33 °C under enhanced and 39.47 °C under reduced heat dissipation.

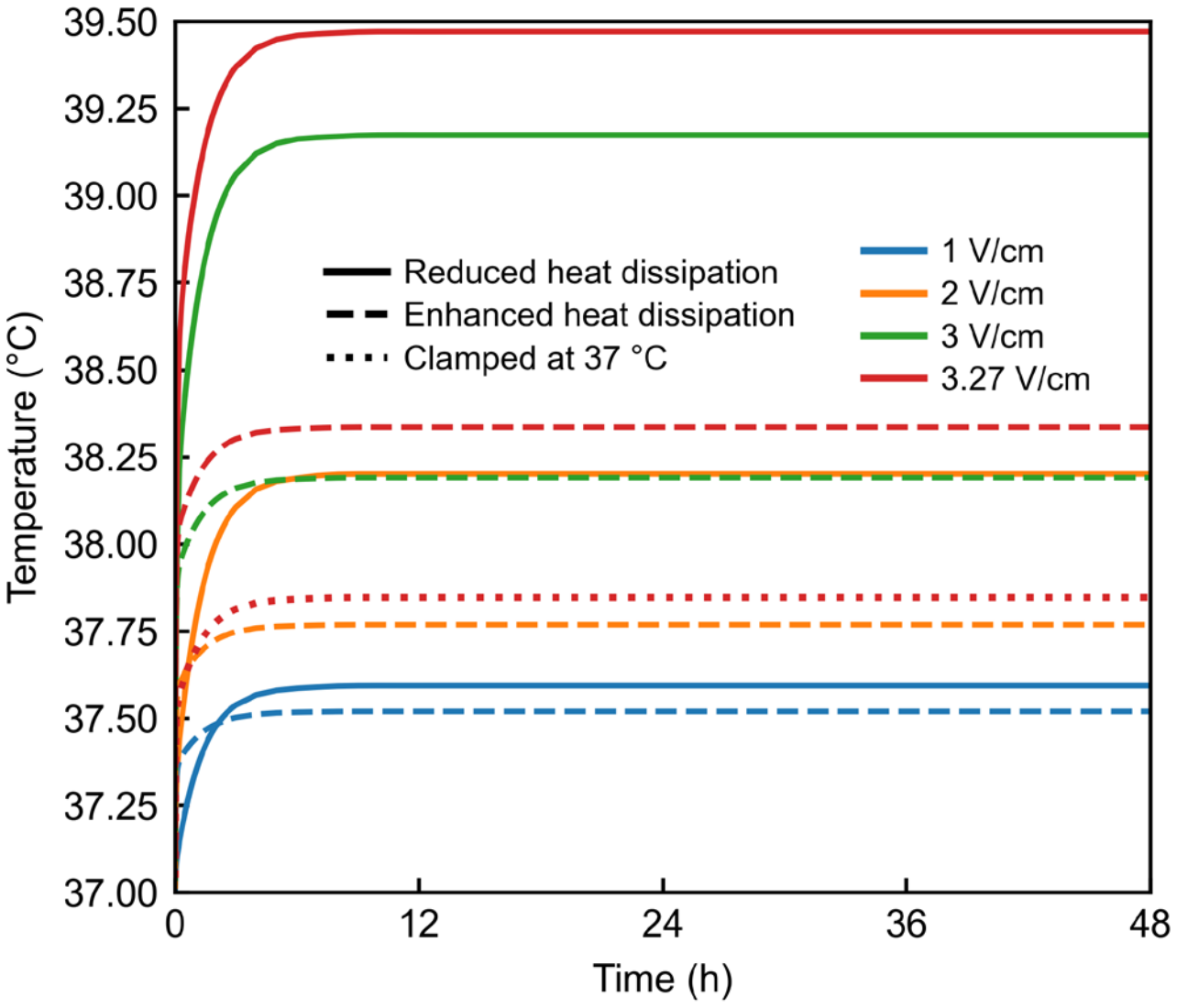

Fig. 7. Simulated temperature evolution at the cell layer over 48 h during 200 kHz electric-field exposure. Temperatures are shown for 1, 2, 3, and 3.27 V/cm under the reduced and enhanced heat-dissipation configurations and for 3.27 V/cm with active temperature clamping using a 37 °C setpoint. Line color indicates electric-field magnitude, while line style indicates the thermal-management condition.

## *D. Temperature-gradient experiments*

To test the effect of sustained mild temperature elevation without an applied electric field, field-free U87MG proliferation was assessed after 48 h under Control and temperatures actively clamped at 37.0, 37.5, 38.0, or 38.5 °C.

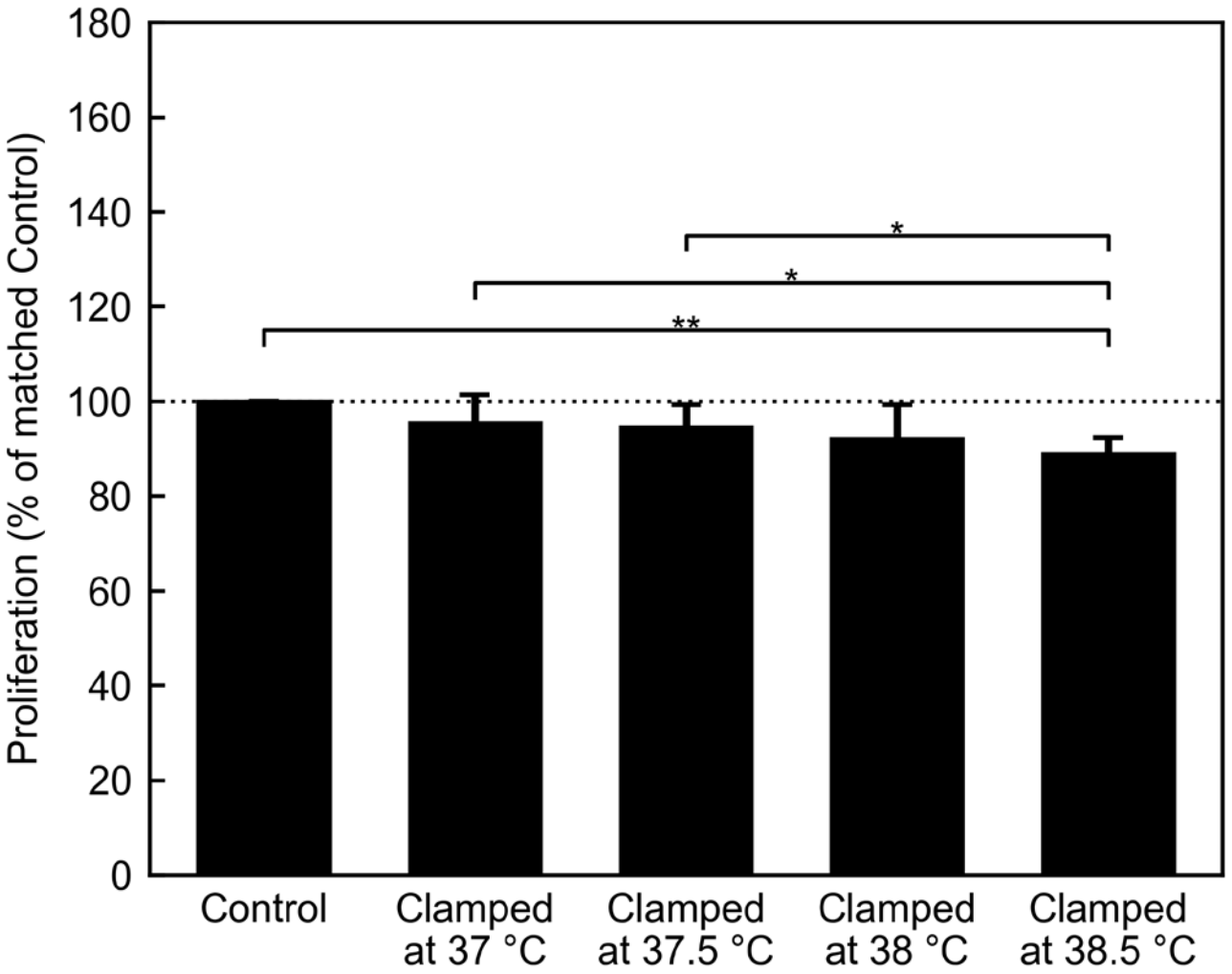

Fig. 8. Temperature-gradient experiment assessing U87MG proliferation after 48 h under Control and temperature-clamped conditions. Proliferation was normalized within each independent experiment to the corresponding Control. Bars show mean ± SD. Statistical comparisons were performed using paired two-sided t-tests. Only statistically significant comparisons are shown.

Proliferation progressively decreased as the clamped temperature increased. Normalized proliferation was 95.4 ± 6.0% for Clamped at 37 °C, 94.6 ± 4.7% for Clamped at 37.5 °C, 92.1 ± 7.2% for Clamped at 38 °C, and 88.8 ± 3.5% for Clamped at 38.5 °C (Fig. 8). Proliferation for Clamped at 38.5 °C was significantly lower than that of Control ($p = 0.0020$), Clamped at 37 °C ($p = 0.0316$), and Clamped at 37.5 °C ($p = 0.0217$), but did not differ significantly from Clamped at 38 °C. All other pairwise comparisons were nonsignificant.

Day 3 medium loss remained at or below 0.33 mL across the temperature-gradient conditions (Supplementary Table S3).

### *E. Frequency experiments*

Frequency dependence was evaluated at 3.27 V/cm and 100 kHz, 200 kHz, 500 kHz, or 2 MHz under reduced heat dissipation, corresponding to a nominal SAR of 80.2 W/kg for each frequency.

As shown in Fig. 9, normalized proliferation was $89.8 \pm 7.4\%$ at 100 kHz, $90.5 \pm 5.2\%$ at 200 kHz, $88.8 \pm 8.4\%$ at 500 kHz, and $86.6 \pm 7.9\%$ at 2 MHz. All four TTFields conditions significantly reduced proliferation relative to Control based on raw paired t-tests ($p = 0.0379$, 0.0154, 0.0411, and 0.0189 for 100 kHz, 200 kHz, 500 kHz, and 2 MHz, respectively). However, all pairwise comparisons among the four TTFields frequencies were nonsignificant, and no systematic frequency-dependent trend was therefore detected under conditions of constant field amplitude and nominally matched SAR.

Day 3 medium loss was $0.11 \pm 0.05$ mL in Control and ranged from 0.19 to 0.25 mL across the four TTFields frequencies, without a frequency-dependent pattern (Supplementary Table S3).

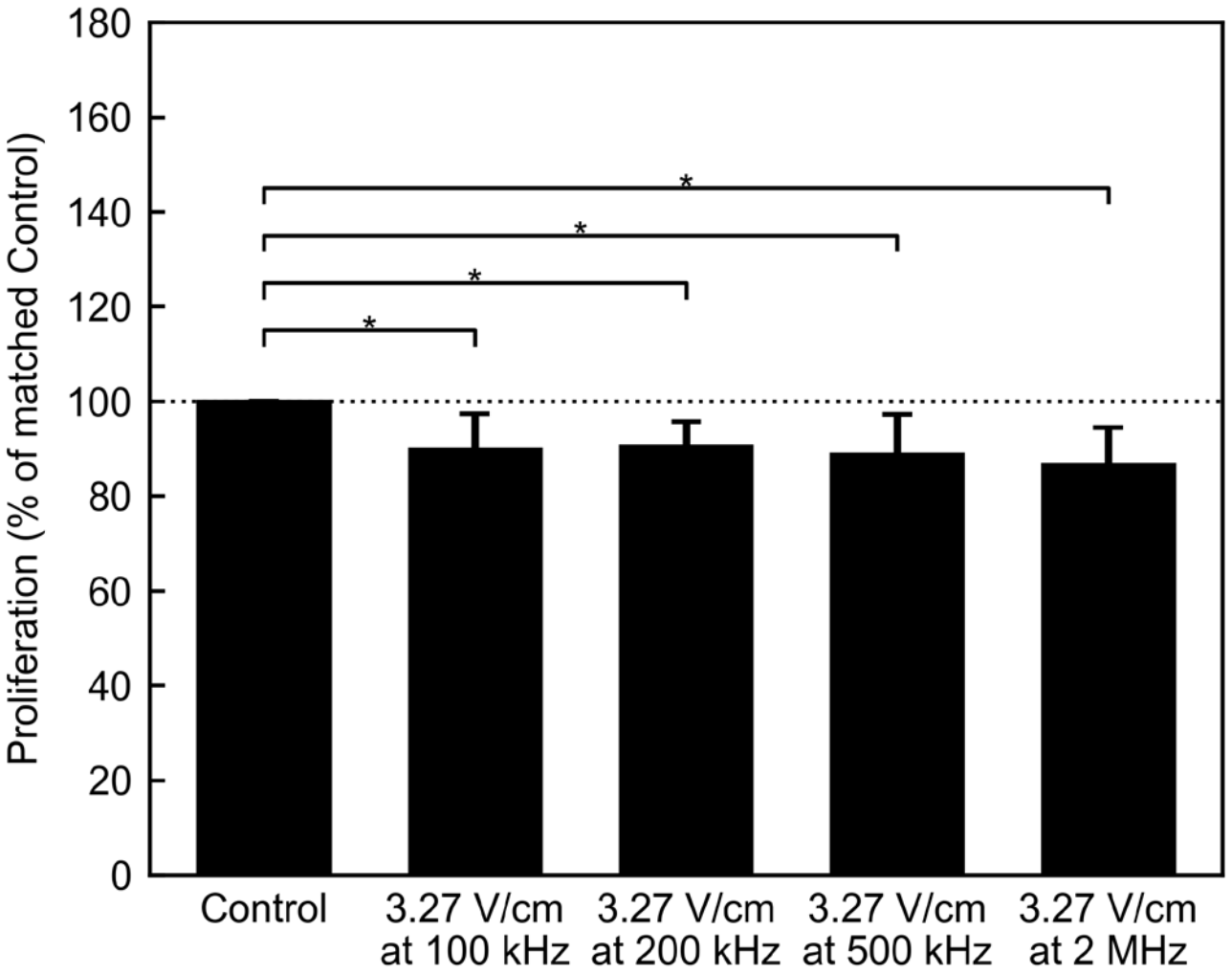

Fig. 9. Frequency comparison of U87MG proliferation after 48 h non-clamped TTFields exposure at 3.27 V/cm. The matched Control and all TTFields conditions at 100 kHz, 200 kHz, 500 kHz, and 2 MHz were evaluated on the plastic-bottom, reduced heat-dissipation stage. Values were normalized to the matched Control, and statistical annotations indicate significant comparisons between each TTFields condition and the Control.

## IV. DISCUSSION

### *A. Interpretation of Results*

As indicated in the Introduction, the present study was motivated by observations from a pilot study suggesting that the effects of TTFields on cell proliferation depended on the material (plastic or copper) of a plate on which the culture chamber rested. These observations have been reproduced here with statistical significance (Fig.2 and Fig.3). Since the underlying material is not in direct contact with the cells, and the possibility of accidental contamination was ruled out, we hypothesized that the differences in proliferation were most likely related to the distinct heat-dissipation properties of the two materials. Owing to its substantially higher thermal conductivity, copper provides a more effective heat sink, facilitating the dissipation of heat generated within the culture chamber through Joule heating.

Another hypothesis we briefly considered was that the electrically conductive copper plate could alter the electric field distribution within the chamber through capacitive coupling across its thin bottom. However, electrical simulations (not reported here) ruled out any substantial field distortion or electrical shunting, indicating that the chamber bottom is sufficiently thick to prevent significant capacitive coupling at the involved frequencies.

The thermal hypothesis is further supported by the thermal simulations here (Fig. 7), which demonstrate that the conditions yielding a significant reduction in cell proliferation (field intensity $\geq 3$ V/cm combined with reduced heat dissipation) differ substantially in temperature from all other experimental conditions.

Yet the thermal contribution may not necessarily be direct but could instead be mediated by changes in medium concentration and, consequently, osmolarity resulting from evaporation. Ravin *et al.* linked accelerated evaporation in a refrigerated TTFields environment to time-varying hyperosmotic conditions [24], whereas Jobson *et al.* reported localized heating-induced water evaporation, increased salt concentration, and biological changes attributed to altered culture-medium composition [25]. For this reason, we assessed medium loss. The similar medium losses observed here under conditions associated with different proliferation outcomes suggest that evaporation is unlikely to be a major contributing factor.

Taken together, these findings support the conclusion that temperature plays a critical role in determining the treatment outcome in our experiments.

Nevertheless, the fact that temperature influences the treatment outcome does not necessarily imply that it is the primary cause of the observed effects. The response could still result from the direct action of the electric field, with temperature acting as a mediating factor. To investigate this possibility, additional experiments were performed to disentangle the contributions of the electric field itself and temperature.

The reduction in cell proliferation observed under non-temperature-controlled conditions was no longer evident when active temperature control was applied during the same TTFields exposure (Fig. 5). Although the simulation indicated a slight temperature elevation, with the temperature-clamped condition stabilizing at approximately 37.85 °C rather than exactly 37 °C, proliferation remained indistinguishable from the paired Control at 37 °C. Because field amplitude, frequency, exposure duration, and electrode configuration were retained while the thermal exposure was substantially reduced, this comparison supports the conclusion that the observed effect was thermal in origin rather than a direct consequence of electric-field exposure.

Further evidence supporting the primary, if not exclusive, role of temperature comes from the temperature-gradient experiments. The field-free temperature-gradient experiments independently confirmed that sustained mild temperature elevation alone can progressively reduce U87MG proliferation (Fig. 8). Although the absence of a significant difference between 38.0 and 38.5 °C precludes establishing whether a thermal threshold exists, the overall trend supports a graded, temperature-dependent response. The small reduction observed under active regulation at 37 °C was present in both the Peltier-controlled conditions of the five-arm experiment and was also observed in the field-free 37 °C arm of the temperature-gradient experiment, suggesting a modest platform-associated effect, possibly related to active thermal regulation, rather than a residual electric-field effect.

Frequency-selective responses have been reported in glioma and other cell models [5], [9], [23], including U87MG [26]. Recent work has proposed time-varying frequency sweeping, based on the idea that a single fixed frequency may only be optimal for a subset of cells in a heterogeneous population and that temporal frequency modulation may improve treatment reproducibility [14]. The existence of a frequency-dependent biological response would provide strong evidence for a non-thermal contribution of the applied electric field. This is because, over the frequency range considered, Joule heating in the culture medium is expected to remain largely frequency-independent, given its predominantly resistive electrical behavior. This consideration motivated us to investigate the frequency dependence of the biological response in our experimental setup. Again, the absence of significant differences from 100 kHz to 2 MHz (Fig. 9) provides further support for a shared thermal contribution under the tested conditions in our setup.

Taken together, these findings lead us to conclude that the TTFields-associated reduction in U87MG cell proliferation observed in our experiments is thermal in origin.

### *B. Comparison with Previous TTFields Studies Considering Thermal Effects*

The present findings agree with the electrothermal decoupling study by Cao *et al.* [18] on the biological importance of TTFields-associated heating but differ in whether a residual field-associated proliferation response persists after thermal compensation. In their study, GL261 cells were exposed at 2 V/cm and 230 kHz, and it was noticed that intrinsic mild hyperthermia was the primary mediator of cytotoxicity and apoptosis, while the thermally compensated electric-field condition retained effects on proliferation and migration, and the combined exposure was synergistic. This supports treating TTFields as an electrothermal exposure rather than assuming that Joule heating is negligible. However, Cao *et al.* observed a residual field-associated proliferation response under their active thermal-compensation protocol, whereas no such response was detected under temperature-clamped conditions in the present platform. Differences in cell model, electrode geometry, thermal-control strategy, exposure parameters, endpoint, or unresolved microscale thermal heterogeneity could explain this discrepancy [18].

In contrast, Ravin *et al.* [10] reported little to no change in U87MG cells proliferation exposed to TTFields with magnitudes ranging from 0 to 3 V/cm, using an experimental system designed to improve thermal and osmolar regulation. These findings are consistent with our results under conditions of enhanced heat dissipation, but contrast with previous studies reporting substantial inhibition of U87MG cells proliferation during exposure to low-magnitude TTFields [13], [26]–[28].

We believe that these discrepancies may largely arise from differences in the experimental platforms. Precise temperature control is certainly a key factor, but another important consideration may be the lack of electric-field uniformity in most experimental setups. More specifically, field enhancement may occur near unbounded electrode due to edge effects, creating localized regions of higher field intensity. Cells located in these regions may be particularly susceptible to localized Joule heating and potentially to direct electric-field-induced damage, including electroporation. Such localized cell damage could, in turn, lead to the release of intracellular components into the culture medium, potentially altering its composition and affecting the proliferation of neighboring cells. Consequently, even if the average electric-field magnitude and temperature within the chamber appear well controlled, local hotspots may produce biological effects that affect the entire cell culture.

(For reference, Table S4 in the Supplementary Materials summarizes the characteristics of the experimental platforms used in selected previous studies.)

### *C. Biological Context of the Thermal Interpretation*

The present experimental findings place the biological consequences of sustained mild heating at the center of the interpretation of the TTFields-associated antiproliferative response.

Most preclinical hyperthermia studies and clinical applications use relatively short exposures at temperatures higher than those central to the present study [29], [30]. Nevertheless, fever-range hyperthermia can activate components of the heat-shock response [31], indicating that these lower temperatures still constitute a biologically detectable stress. Importantly, cellular responses also depend on exposure duration: temperature increases that may be innocuous over short periods can have significant biological consequences when sustained for several hours or even days [20]. Healthy cells generally tolerate transient fever-range hyperthermia by mounting adaptive stress responses, while certain immune-cell subsets show enhanced trafficking and activation under these conditions [32], [33]. Conversely, cancer-cell viability and growth can be reduced during prolonged mild or fever-range hyperthermia [19], [20], [34]. Postmitotic cells have also been reported to be more resistant to hyperthermia than actively dividing cells [35]. This preferential thermosensitivity of proliferating cells parallels a defining characteristic commonly attributed to TTFields: stronger effects on rapidly dividing cells [36], with shorter cellular doubling times associated with greater TTFields sensitivity [37].

Consistent with this preferential thermosensitivity of proliferating cells, susceptibility to hyperthermia varies across the cell cycle, with mitosis and S phase among the most heat-sensitive stages [38]–[40]. During mitosis, hyperthermia can disrupt spindle organization and promote multipolar spindle formation, potentially leading to division errors, delayed mitotic progression, or mitotic catastrophe [41]–[43]. Hyperthermia can also induce DNA damage and interfere with DNA-repair processes, with early S phase showing particular sensitivity to heat stress [40], [44]–[46]. TTFields exposure has likewise been associated with aberrant mitosis, impaired spindle assembly, and DNA-damage accumulation [11].

The biological overlap between TTFields exposure and hyperthermia extends beyond mitotic perturbations and DNA damage. Autophagy has been reported during both TTFields exposure and mild heat stress [11], [47]. In preclinical studies, TTFields have also been reported to reversibly increase blood–brain barrier (BBB) permeability [48], whereas BBB permeability depends on brain temperature and has been observed to increase at fever-range temperatures [49]. Hyperthermia is consequently being investigated as a means of transiently modulating BBB permeability [50]. Immune modulation constitutes another point of convergence: TTFields have been associated with antitumor immune responses [11], while fever-range hyperthermia regulates immune-cell trafficking and activation [32], [33] and can enhance tumor immunogenicity and antitumor immunity [51].

Finally, it is noteworthy that prolonged fever-range hyperthermia has been reported to reduce the viability of glioblastoma and non-small cell lung cancer cells *in vitro* [20], two cancer types for which TTFields devices have FDA-approved indications [52], [53].

These correspondences strengthen the biological rationale for considering sustained mild heating as a previously underappreciated component of TTFields biology.

### *D. Limitations and Implications*

This study used a single U87MG monolayer model and repeated cell counting without pathway-specific markers of apoptosis, senescence, mitotic catastrophe, autophagy, or heat-shock responses. The complete temperature history during non-clamped TTFields exposure was not directly measured. Moreover, no field-free condition reproduced the complete spatial and temporal thermal history of non-clamped exposure; therefore, the thermal dose, which depends on temperature–time history, spatial distribution, heated volume, and heat-transfer pathway, could not be fully resolved. The 0.5 °C temperature resolution and limited number of assays did not permit identification of a possible inhibition threshold. Medium osmolality, pH, and electrode products were not measured, and the medium-loss procedure could not distinguish water retained as condensate from water escaping the chamber.

Because no non-malignant cell line was included, the present study cannot determine whether the thermal response in U87MG is cancer selective. Thermal sensitivity depends on cell type, temperature, and exposure duration, and non-malignant cells should not be assumed to be uniformly resistant; Kalamida *et al*. reported high sensitivity of normal MRC5 fibroblasts to 40 °C [19].

Caution should be exercised when extrapolating the thermal interpretation established here to clinical TTFields applications, as tissues, including brain tissue, differ from a sealed monolayer culture in perfusion, architecture, thermal transport, extracellular-fluid turnover, immune activity, and electrode spacing. Rather, the present findings show that *in vitro* responses must be interpreted by explicitly considering Joule heating, heat dissipation, and the physicochemical conditions created by the exposure platform. Future studies should combine spatially resolved thermometry, complete temperature histories, electrical and thermal dosimetry, medium-loss and osmolality measurements, electrochemical characterization, and pathway-specific analyses across multiple malignant and non-malignant two- and three-dimensional models.

## V. Conclusion

Under the tested conditions, the TTFields-associated reduction in U87MG proliferation was thermal in origin. This conclusion is supported by the dependence of the response on heat dissipation conditions, its disappearance under temperature clamping, its reproduction under field-free mild heating, and the absence of a distinct frequency dependence. These findings identify Joule heating and its associated thermal load as key determinants of *in vitro* responses to TTFields, highlighting the need to explicitly account for thermal effects when interpreting their underlying mechanism or mechanisms of action.

## Acknowledgment

The authors used OpenAI ChatGPT to assist with language editing and restructuring of the Abstract, Introduction, Materials and Methods, Results, Discussion, and Conclusion, and with the development and checking of Python code used to generate the proliferation figures. All experimental data, calculations, statistical analyses, citations, and scientific interpretations were independently reviewed and verified by the authors, who take full responsibility for the final content. The authors would like to thank Aleix Ruf for his assistance in evaluating the accuracy of the imaging methods.

Part of the work was performed in the μFabLab at the Barcelona Biomedical Research Park (PRBB). Antoni Ivorra gratefully acknowledges the financial support by ICREA under the ICREA Academia programme.

## References

[1] J.-Y. Sung and K. Hwang, “Glioblastoma: Epidemiology, molecular pathogenesis, diagnosis, management, and therapeutic resistance,” *Mol. Biomed.*, vol. 7, no. 1, Art. no. 63, 2026.

[2] O. Rominiyi *et al.*, “Tumour treating fields therapy for glioblastoma: Current advances and future directions,” *Br. J. Cancer*, vol. 124, no. 4, pp. 697–709, 2021.

[3] Y. Chen *et al.*, “Advances in tumor treating fields for solid tumors: Mechanism, evidence and future outlook,” *Crit. Rev. Oncol. Hematol.*, vol. 221, Art. no. 105194, 2026.

[4] I. Fuso Nerini *et al.*, “Selective antitumor activity of Tumor Treating Fields (TTFields) involving molecular factors in cancer cells and tumor microenvironment,” *Transl. Oncol.*, vol. 62, Art. no. 102556, 2025.

[5] H. T. Le *et al.*, “Real-time monitoring of the effect of tumour-treating fields on cell division using live-cell imaging,” *Cells*, vol. 11, no. 17, Art. no. 2712, 2022.

[6] E. Neuhaus *et al.*, “Alternating Electric Fields (TTFields) activate Cav1.2 channels in human glioblastoma cells,” *Cancers*, vol. 11, no. 1, Art. no. 110, 2019.

[7] Y. Xiao *et al.*, “Tumor Treating Fields: A review of computational strategies for thermal safety and personalization treatment,” *IEEE Trans. Biomed. Eng.*, vol. 73, no. 6, pp. 2199–2213, 2026.

[8] A. A. Aguilar *et al.*, “Permeabilizing cell membranes with electric fields,” *Cancers*, vol. 13, no. 9, Art. no. 2283, 2021.

[9] Y. Porat *et al.*, “Determining the optimal inhibitory frequency for cancerous cells using Tumor Treating Fields (TTFields),” *J. Vis. Exp.*, no. 123, Art. no. e55820, 2017.

[10] R. Ravin *et al.*, “‘Tumor Treating Fields’ delivered via electromagnetic induction have varied effects across glioma cell lines and electric field amplitudes,” *Am. J. Cancer Res.*, vol. 14, no. 2, pp. 562–584, 2024.

[11] J. C. Moser *et al.*, “The mechanisms of action of Tumor Treating Fields,” *Cancer Res.*, vol. 82, no. 20, pp. 3650–3658, 2022.

[12] S. Schlieper-Scherf *et al.*, “Disrupting glioblastoma networks with tumor treating fields (TTFields) in in vitro models,” *J. Neurooncol.*, vol. 170, no. 1, pp. 139–151, 2024.

[13] Y. Tang *et al.*, “Improving the efficiency of tumor treating fields delivery in tumor cell proliferation inhibition through conductive electrodes,” *Bioelectrochemistry*, vol. 170, Art. no. 109244, 2026.

[14] Y. Kawamura and K. Kurata, “Enhancement of tumor-treating field efficacy by time-varying frequency sweeping,” *IEEE Trans. Biomed. Eng.*, early access, Jun. 8, 2026, doi: 10.1109/TBME.2026.3701108.

[15] X. Yang *et al.*, “Technical note: Computational study on thermal management schemes for tumor-treating fields therapy,” *Med. Phys.*, vol. 51, no. 10, pp. 7632–7644, 2024.

[16] N. Mikic *et al.*, “Tumor-treating fields dosimetry in glioblastoma: Insights into treatment planning, optimization, and dose–response relationships,” *Neurooncol. Adv.*, vol. 6, no. 1, Art. no. vdae032, 2024.

[17] N. Gentilal and P. C. Miranda, “Heat transfer during TTFields treatment: Influence of the uncertainty of the electric and thermal parameters on the predicted temperature distribution,” *Comput. Methods Programs Biomed.*, vol. 196, Art. no. 105706, 2020.

[18] B. Cao *et al.*, “Electrothermal decoupling for investigating tumor treating fields of glioblastoma,” *Phys. Med. Biol.*, vol. 71, no. 8, Art. no. 085011, 2026.

[19] D. Kalamida *et al.*, “Fever-range hyperthermia vs. hypothermia effect on cancer cell viability, proliferation and HSP90 expression,” *PLoS One*, vol. 10, no. 1, Art. no. e0116021, 2015.

[20] Y. Jo *et al.*, “Efficacy of mild hyperthermia in cancer therapy: Balancing temperature and duration,” *Oncologie*, vol. 27, no. 3, pp. 423–430, 2025.

[21] Y. Jo *et al.*, “The combination of tumor treating fields and hyperthermia has synergistic therapeutic effects in glioblastoma cells by downregulating STAT3,” *Am. J. Cancer Res.*, vol. 12, no. 3, pp. 1423–1432, 2022.

[22] L. Bai *et al.*, “Establishment of Tumor Treating Fields combined with mild hyperthermia as novel supporting therapy for pancreatic cancer,” *Front. Oncol.*, vol. 11, Art. no. 738801, 2021.

[23] L. Berkelmann *et al.*, “Tumour-treating fields (TTFields): Investigations on the mechanism of action by electromagnetic exposure of cells in telophase/cytokinesis,” *Sci. Rep.*, vol. 9, no. 1, Art. no. 7362, 2019.

[24] R. Ravin *et al.*, “A novel in vitro device to deliver induced electromagnetic fields to cell and tissue cultures,” *Biophys. J.*, vol. 119, no. 12, pp. 2378–2390, 2020.

[25] I. Jobson *et al.*, “Advancing cancer therapy with custom-built alternating electric field devices,” *Bioelectron. Med.*, vol. 11, Art. no. 2, 2025.

[26] X.-W. Xiang *et al.*, “Glioblastoma behavior study under different frequency electromagnetic field,” *iScience*, vol. 26, no. 12, Art. no. 108575, 2023.

[27] J.-Y. Kim *et al.*, “Sorafenib increases tumor treating fields-induced cell death in glioblastoma by inhibiting STAT3,” *Am. J. Cancer Res.*, vol. 10, no. 10, pp. 3475–3486, 2020.

[28] K. Novikova, “The effect of combination treatment with temozolomide, Tumor Treating Fields, and TAS-119 on glioblastoma cell culture,” doctoral dissertation, Faculty of Medicine, Technische Universität Dresden, Dresden, Germany, 2025.

[29] W. Zhu *et al.*, “The role of hyperthermia in the treatment of tumor,” *Crit. Rev. Oncol. Hematol.*, Art. no. 104541, 2024.

[30] G. Fiorentini *et al.*, “Locoregional hyperthermia in cancer treatment: A narrative review with updates and perspectives,” *Onco*, vol. 5, no. 2, Art. no. 26, 2025.

[31] I. S. Singh and J. D. Hasday, “Fever, hyperthermia and the heat shock response,” *Int. J. Hyperthermia*, vol. 29, no. 5, pp. 423–435, 2013.

[32] B. A. Wilander and J. C. Rathmell, “Metabolic and stress response adaptations in T cells to fever and physiological heat,” *Trends Immunol.*, vol. 46, no. 3, pp. 195–205, 2025.

[33] S. S. Evans *et al.*, “Fever and the thermal regulation of immunity: The immune system feels the heat,” *Nat. Rev. Immunol.*, vol. 15, no. 6, pp. 335–349, 2015.

[34] S. Zhu *et al.*, “Culture at a higher temperature mildly inhibits cancer cell growth but enhances chemotherapeutic effects by inhibiting cell-cell collaboration,” *PLoS One*, vol. 10, no. 10, Art. no. e0137042, 2015.

[35] V. R. Khan and I. R. Brown, “The effect of hyperthermia on the induction of cell death in brain, testis, and thymus of the adult and developing rat,” *Cell Stress Chaperones*, vol. 7, no. 1, pp. 73–90, 2002.

[36] G. Tanzhu *et al.*, “The schemes, mechanisms and molecular pathway changes of Tumor Treating Fields (TTFields) alone or in combination with radiotherapy and chemotherapy,” *Cell Death Discov.*, vol. 8, Art. no. 416, 2022.

[37] Y. Jo *et al.*, “Selective toxicity of tumor treating fields to melanoma: An in vitro and in vivo study,” *Cell Death Discov.*, vol. 4, Art. no. 46, 2018.

[38] B. Hildebrandt *et al.*, “The cellular and molecular basis of hyperthermia,” *Crit. Rev. Oncol. Hematol.*, vol. 43, no. 1, pp. 33–56, 2002.

[39] A. Westra and W. C. Dewey, “Variation in sensitivity to heat shock during the cell-cycle of Chinese hamster cells in vitro,” *Int. J. Radiat. Biol. Relat. Stud. Phys. Chem. Med.*, vol. 19, no. 5, pp. 467–477, 1971.

[40] A. L. Oei *et al.*, “Effects of hyperthermia on DNA repair pathways: One treatment to inhibit them all,” *Radiat. Oncol.*, vol. 10, Art. no. 165, 2015.

[41] H. M. J. Hut *et al.*, “Hsp70 protects mitotic cells against heat-induced centrosome damage and division abnormalities,” *Mol. Biol. Cell*, vol. 16, no. 8, pp. 3776–3785, 2005.

[42] A. Pawlik *et al.*, “Hyperthermia induces cytoskeletal alterations and mitotic catastrophe in p53-deficient H1299 lung cancer cells,” *Acta Histochem.*, vol. 115, no. 1, pp. 8–15, 2013.

[43] N. Li *et al.*, “Mild microwave hyperthermia promotes mitotic catastrophe, induces time-delayed cGAS-STING activation and restores sensitivity to anti-PDL1 therapy in Pan02 pancreatic cancer model,” *Oncoimmunology*, vol. 14, no. 1, Art. no. 2602216, 2025.

[44] I. Gorbaslieva *et al.*, “Temperature-dependent effects of induced hyperthermia, including whole-body hyperthermia, on the hallmarks of cancer: A systematic review,” *Cancers*, vol. 17, no. 23, Art. no. 3824, 2025.

[45] O. L. Kantidze et al., “Heat stress-induced DNA damage,” *Acta Naturae*, vol. 8, no. 2, pp. 75–78, 2016.

[46] N. V. Petrova *et al.*, “Early S-phase cell hypersensitivity to heat stress,” *Cell Cycle*, vol. 15, no. 3, pp. 337–344, 2016.

[47] M. Grondin *et al.*, “Mild heat shock at 40 °C increases levels of autophagy: Role of Nrf2,” *Cell Stress Chaperones*, vol. 29, no. 4, pp. 567–588, 2024.

[48] E. Salvador *et al.*, “Tumor Treating Fields (TTFields) reversibly permeabilize the blood–brain barrier in vitro and in vivo,” *Biomolecules*, vol. 12, no. 10, Art. no. 1348, 2022.

[49] E. A. Kiyatkin and H. S. Sharma, “Permeability of the blood-brain barrier depends on brain temperature,” *Neuroscience*, vol. 161, no. 3, pp. 926–939, 2009.

[50] K. Liang *et al.*, “Insights into the mechanism of reversible blood-brain barrier opening via second near-infrared region excited gold nanorods photothermal effect: Regulation of the tight junction protein occludin,” *Smart Molecules*, vol. 3, no. 3, 2025.

[51] S. Lee *et al.*, “Immunogenic effect of hyperthermia on enhancing radiotherapeutic efficacy,” *Int. J. Mol. Sci.*, vol. 19, no. 9, Art. no. 2795, 2018.

[52] U.S. Food and Drug Administration, “Premarket approval: Optune, P100034/S013,” Oct. 5, 2015.

[53] U.S. Food and Drug Administration, “Premarket approval: Optune Lua, P230042,” Oct. 15, 2024.

# Supplementary Materials

## Thermal Origin of Tumor Treating Fields–Associated Proliferation Inhibition in an In Vitro U87MG Model

Burak Altun, Aracelys García-Moreno, Leslie Vallet, Ferran Camps, Masoud Hosseinidoost, and Antoni Ivorra

*References cited in the Supplementary Materials are numbered independently from those in the main manuscript and are listed at the end of this document.*

## Supplementary Methods

### S1. Detailed Experimental Design

Five independent replicates were performed for each frequency experimental series. Treatments began following Day 1 imaging and continued for approximately 48 h. Culture-chamber positions and electrode-integrated lids were rotated between replicates, where applicable, to reduce possible systematic effects associated with stage location or individual hardware components. The same imaging and analysis procedures were used across all experimental series. Representative photographs of the experimental hardware and the experimental configurations are shown in Figs. S9–S13.

#### S1.1. Field-Strength Experiments with Enhanced and Reduced Heat Dissipation

This series compared the following conditions:

- Control;
- 0 V/cm sham;
- TTFields at 1 V/cm and 200 kHz;
- TTFields at 2 V/cm and 200 kHz;
- TTFields at 3 V/cm and 200 kHz.

The complete experimental series was conducted separately using the enhanced and reduced heat-dissipation configurations. Five independent replicates were performed for each stage configuration.

#### S1.2. Five-Arm Experiments

The five-arm experiments comprised the following conditions:

- **Control:** no electrode-integrated lid and no applied electric field;
- **0 V/cm sham:** electrode-integrated lid present without an applied electric field;
- **Non-clamped TTFields:** 3.27 V/cm at 200 kHz using the reduced heat-dissipation configuration;
- **Temperature-clamped TTFields:** 3.27 V/cm at 200 kHz with active Peltier control at 37.0 °C;

- **Control at 37 °C:** Peltier-controlled condition maintained at 37.0 °C without an electrode-integrated lid or applied electric field.

The Control, 0 V/cm sham, and non-clamped TTFields conditions were evaluated using the reduced heat-dissipation configuration, whereas in the temperature-clamped TTFields and Control at 37 °C the culture-chamber was resting on the cooling Peltier stage.

### S1.3. Temperature-Gradient Experiments

The temperature-gradient experiments assessed proliferation without an applied electric field under the following conditions:

- Control without active temperature regulation;
- Clamped at 37.0 °C;
- Clamped at 37.5 °C;
- Clamped at 38.0 °C;
- Clamped at 38.5 °C.

The Clamped at 37.0 °C condition was maintained using a cooling Peltier stage. The Clamped at 37.5, 38.0, and 38.5 °C conditions were maintained using heating Peltier stages. The Control chamber was placed on the reduced heat-dissipation stage without active temperature regulation.

### S1.4. Frequency Experiments

The frequency experiments comprised the following conditions:

- Control;
- TTFields at 3.27 V/cm and 100 kHz;
- TTFields at 3.27 V/cm and 200 kHz;
- TTFields at 3.27 V/cm and 500 kHz;
- TTFields at 3.27 V/cm and 2 MHz.

All TTFields frequency conditions were applied continuously for approximately 48 h using the reduced heat-dissipation configuration. The peak field amplitude was maintained at 3.27 V/cm, corresponding to a nominal specific absorption rate of 80.2 W/kg, across all frequency conditions.

## S2. Data Processing, Normalization, and Statistical Analysis

### S2.1. Experiment-Level Data Processing and Normalization

Position-level growth values were calculated from the paired Day 1 and Day 3 cell counts as described in Section II-E of the main manuscript. The four position-level values were averaged to obtain one mean growth value for each condition within each independent replicate.

Where applicable, growth for each condition was normalized within the same experiment to the corresponding matched Control:

$$P_j = \frac{\bar{G}_j}{\bar{G}_{\text{Control}}} \times 100,$$

where $P_j$ denotes normalized proliferation for condition $j$, and $\bar{G}_j$ and $\bar{G}_{\text{Control}}$ denote the mean growth values for condition $j$ and its matched Control, respectively. The matched Control was therefore set to 100% within each independent experiment.

For the secondary analysis of the five-arm experiment, the three conditions most directly evaluating thermal causality, non-clamped TTFields, temperature-clamped TTFields, and Control at 37 °C, were re-expressed relative to the paired Peltier-controlled Control at 37 °C.

## S2.2. Statistical Comparisons

Data organization and calculations were performed in Python 3.10.9 using NumPy 2.2.5, pandas 2.2.3, and SciPy 1.15.3. Statistical comparisons were performed using the *scipy.stats.ttest_rel* function, corresponding to two-sided paired t-tests. For each comparison, the values for the two conditions were paired within each of the five independent experiments

Raw, unadjusted *p*-values were used, and $p < 0.05$ was considered statistically significant. Statistical significance was represented as $*p < 0.05$, $**p < 0.01$, and $***p < 0.001$.

Data are presented as mean ± SD across five experiment-level values.

## S2.3. Graphical Presentation

Figures were generated using Matplotlib 3.10.1. Proliferation data were displayed using black bars representing the experiment-level mean and error bars representing SD. Only statistically significant comparison brackets were displayed in the figures.

# S3. Computational Modeling

The computational geometry and domain assignments used in the model are shown in Fig. S1.

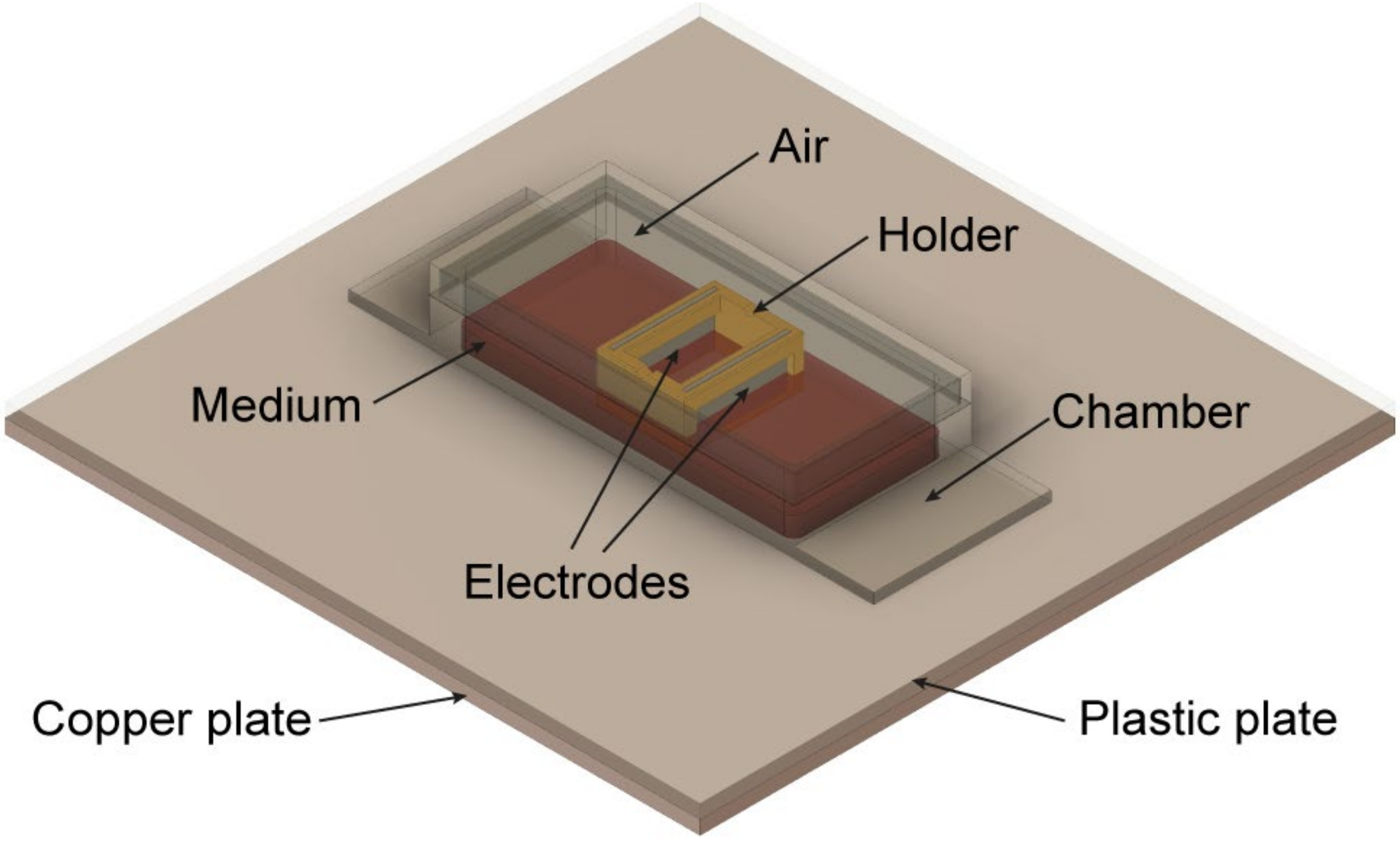

Fig. S1. Three-dimensional geometry of the experimental setup used for finite-element simulations in COMSOL Multiphysics 6.0. Labels indicate the computational domains used to assign material properties, boundary conditions, and multiphysics interfaces.

Electric potential and ground boundary conditions were assigned to the stimulation electrodes. Convective heat-flux boundary conditions were applied to all external chamber surfaces and to the air headspace above the culture medium. Natural-convection heat-transfer coefficients in air are commonly reported in the range of 2–25 $W\ m^{-2}\ K^{-1}$, depending on geometry, surface orientation, temperature difference, and characteristic length. Values around 5 $W\ m^{-2}\ K^{-1}$ are frequently adopted in biological and laboratory-scale thermal models [S1], [S2]. Considering the high-humidity, low-airflow environment inside the incubator, as well as the influence of surface orientation on natural convection, heat-transfer coefficients of 5 $W\ m^{-2}\ K^{-1}$ for the air headspace, 4 $W\ m^{-2}\ K^{-1}$ for vertical surfaces, and 3 $W\ m^{-2}\ K^{-1}$ for horizontal surfaces were used. Sensitivity analyses indicated that orientation-dependent convection coefficients had only a minor influence on the predicted temperatures.

A thermal contact constriction conductance model was used to represent the interfaces between the culture chamber and the copper/plastic stage. Different thermal contact conductances were assigned to the interfaces to account for variations in contact pressure and surface conformity between the materials. Values of 120 $W·m^{-2}·K^{-1}$, 140 $W·m^{-2}·K^{-1}$ and 160 $W·m^{-2}·K^{-1}$ were assigned to the chamber-plastic, plastic-copper and chamber copper interfaces, respectively [S3]. Sensitivity analysis indicated that these values remained within the uncertainty range of the contact-resistance model and did not alter the qualitative conclusions of the simulations.

Buoyancy-driven flow within the culture medium was modeled as incompressible flow including gravitational forces. Density variations driving natural convection were introduced through the Boussinesq approximation. A no-slip boundary condition was applied at all solid-fluid interfaces, and a slip boundary condition was applied to the medium-air interface.

A frequency-transient study was used, solving the electric field in the frequency domain at 200 kHz, while the thermal and flow fields were solved in the time domain. The transient simulation was carried out until the experimental endpoint (48 h), enabling direct comparison between simulated results and experimental measurements. For the frequency comparison at 3.27 V/cm, the model was evaluated at 100 kHz, 200 kHz, 500 kHz, and 2 MHz (Fig. S7)

The material properties used in the model, including the density and viscosity of DMEM [S4], are listed in Table S1. The electrical conductivity of the culture medium was experimentally measured between 33 and 41 °C and was observed to vary approximately linearly with temperature. Accordingly, a temperature-dependent interpolation function was implemented in COMSOL. The experimentally measured conductivity values used to define this interpolation are listed in Table S2. The material properties assigned to the chamber and plastic plate domains were based on representative commercial grades used in biomedical and laboratory applications. The chamber was modeled as an optical-grade cyclic olefin polymer (COP) using Zeonex® 480R as the reference material, while the support plate was modeled as general-purpose polystyrene (GPPS) using STYRON™ 2678 MED as the reference material. The air headspace above the culture medium was modeled as humid air at 37 °C and 95% relative humidity, representative of incubator conditions.

Two effects related to evaporation were incorporated. First, medium conductivity increased as a result of the higher concentration of dissolved ions caused by water loss. Assuming conservation of dissolved ions, the conductivity correction was proportional to the ratio between the initial and remaining medium volumes, $V_0/(V_0-\Delta V)$. Second, evaporative cooling was modeled as a heat-flux boundary condition at the medium-air interface, calculated from the evaporation rate and the latent heat of vaporization. Both effects were implemented using normalized exponential functions constrained by the measured initial and final medium volumes for each electric field condition (Table S3) and adjusted based on the experimentally observed temperature stabilization profile. All remaining material properties were assumed constant over the simulated temperature range. All remaining material properties were assumed constant over the simulated temperature range.

The computational domain was discretized using an automatically generated tetrahedral mesh containing approximately $1.76 \times 10^5$ elements. Sensitivity analyses were performed to evaluate the influence of thermal contact conductance, convection coefficients, temperature-dependent properties, and evaporation-induced conductivity changes. Among these factors, thermal contact conductance was identified as the dominant source of uncertainty in the predicted temperatures, whereas the other parameters produced comparatively minor effects.

**TABLE S1**

**ELECTRICAL AND THERMAL PROPERTIES OF MATERIALS USED IN THE FINITE ELEMENT MODEL**

**$\rho_0$ – Density @ 37 °C, β – Volumetric thermal expansion coefficient, T – Temperature, $T_{inc}$ – Incubator temperature (37 ºC), COC – Cyclic Olefin Copolymer, PS - Polystyrene**

| Material | Electrical Conductivity σ (S/m) | Relative Permittivity ε | Density ρ ($kg/m^3$) | Dynamic Viscosity μ (Pa·s) | Thermal Conductivity k (W/(m·K)) | Heat Capacity Cp (J/(kg·K) |
| --- | --- | --- | --- | --- | --- | --- |
| Medium | Experimental (See Table S2) | 74 [S5] | $\rho_0 = 1009$ [S4] | $9.3 \times 10^{-4}$ [S4] | 0.62 [S5] | 4178 [S5] |
| Resin (holder) | $5.6 \times 10^{-15}$ [S6] | 3.3 [S6] | 1190 [S7] | - | 0.28 [S8] | 1800 [S8] |
| COP/COC (Chamber) | $1 \times 10^{-17}$ [S9] | 2.3 [S9] | 1010 [S9] | - | 0.12 [S10] | 1300 [S10] |
| PS (Plate) | $1 \times 10^{-15}$ [S12] | 2.5 [S11] | 1040 [S11] | - | 0.12 [S12] | 1200 [S12] |
| Copper | $5.95 \times 10^{7}$ [S13] | 1 | 8960 [S13] | - | 400 [S13] | 385 [S13] |
| Platinum | $9.43 \times 10^{6}$ [S13] | 1 | 21450 [S13] | - | 72 [S13] | 133 [S13] |
| Incubator Air | $1 \times 10^{-14}$ [S14] | 1.001 [S14] | 1.113 [S14] | - | 0.0265 [S14] | 1038 [S14] |

**TABLE S2**

**EXPERIMENTALLY MEASURED TEMPERATURE DEPENDENCE OF THE ELECTRICAL CONDUCTIVITY OF MEDIUM**

| Temperature (°C) | Conductivity σ (S/m) |
| --- | --- |
| 33.4 | 1.402 |
| 34.8 | 1.425 |
| 35.8 | 1.445 |
| 36.4 | 1.460 |

| Temperature (°C) | Conductivity $\sigma$ (S/m) |
| --- | --- |
| 37.4 | 1.476 |
| 39.2 | 1.496 |
| 40.5 | 1.530 |

**TABLE S3**

**DAY 3 EVAPORATION-RELATED MEDIUM LOSS ACROSS EXPERIMENTAL CONDITIONS**

| Experimental series | Treatment-stage configuration | Condition | Medium loss at Day 3 (mL), mean ± SD |
| --- | --- | --- | --- |
| Field-Strength | Enhanced heat dissipation | Control | 0.10 ± 0.00 |
| Field-Strength | Enhanced heat dissipation | 0 V/cm sham | 0.12 ± 0.13 |
| Field-Strength | Enhanced heat dissipation | 1 V/cm at 200 kHz | 0.17 ± 0.14 |
| Field-Strength | Enhanced heat dissipation | 2 V/cm at 200 kHz | 0.15 ± 0.16 |
| Field-Strength | Enhanced heat dissipation | 3 V/cm at 200 kHz | 0.23 ± 0.10 |
| Field-Strength | Reduced heat dissipation | Control | 0.07 ± 0.07 |
| Field-Strength | Reduced heat dissipation | 0 V/cm sham | 0.08 ± 0.03 |
| Field-Strength | Reduced heat dissipation | 1 V/cm at 200 kHz | 0.13 ± 0.03 |
| Field-Strength | Reduced heat dissipation | 2 V/cm at 200 kHz | 0.22 ± 0.10 |
| Field-Strength | Reduced heat dissipation | 3 V/cm at 200 kHz | 0.25 ± 0.05 |

| Experimental series | Treatment-stage configuration | Condition | Medium loss at Day 3 (mL), mean ± SD |
| --- | --- | --- | --- |
| Five-arm | Reduced heat dissipation | Control | 0.12 ± 0.08 |
| Five-arm | Reduced heat dissipation | 0 V/cm sham | 0.10 ± 0.04 |
| Five-arm | Reduced heat dissipation | Non-clamped 3.27 V/cm at 200 kHz | 0.22 ± 0.08 |
| Five-arm | Cooling Peltier stage | 3.27 V/cm at 200 kHz clamped at 37 °C | 0.13 ± 0.04 |
| Five-arm | Cooling Peltier stage | Control at 37 °C | 0.00 ± 0.00 |
| Frequency | Reduced heat dissipation | Control | 0.11 ± 0.05 |
| Frequency | Reduced heat dissipation | 3.27 V/cm at 100 kHz | 0.20 ± 0.04 |
| Frequency | Reduced heat dissipation | 3.27 V/cm at 200 kHz | 0.19 ± 0.03 |
| Frequency | Reduced heat dissipation | 3.27 V/cm at 500 kHz | 0.25 ± 0.07 |
| Frequency | Reduced heat dissipation | 3.27 V/cm at 2 MHz | 0.25 ± 0.05 |
| Temperature gradient | Reduced heat dissipation | Control | 0.13 ± 0.04 |
| Temperature gradient | Cooling Peltier stage | Clamped at 37.0 °C | 0.05 ± 0.09 |
| Temperature gradient | Heating Peltier stage | Clamped at 37.5 °C | 0.03 ± 0.04 |
| Temperature gradient | Heating Peltier stage | Clamped at 38.0 °C | 0.25 ± 0.08 |
| Temperature gradient | Heating Peltier stage | Clamped at 38.5 °C | 0.33 ± 0.08 |

Values are presented as mean ± SD and were calculated relative to the initial 3 mL medium volume. Condensate on the inner surface of the chamber lid was not recovered; therefore, the reported values represent evaporation-related loss from the liquid culture medium, including evaporated water retained within the chamber as lid condensate. The practical uncertainty associated with manual measurement using a graduated serological pipette was estimated to be approximately 0.05 mL.

## S3.1. Simulation Results

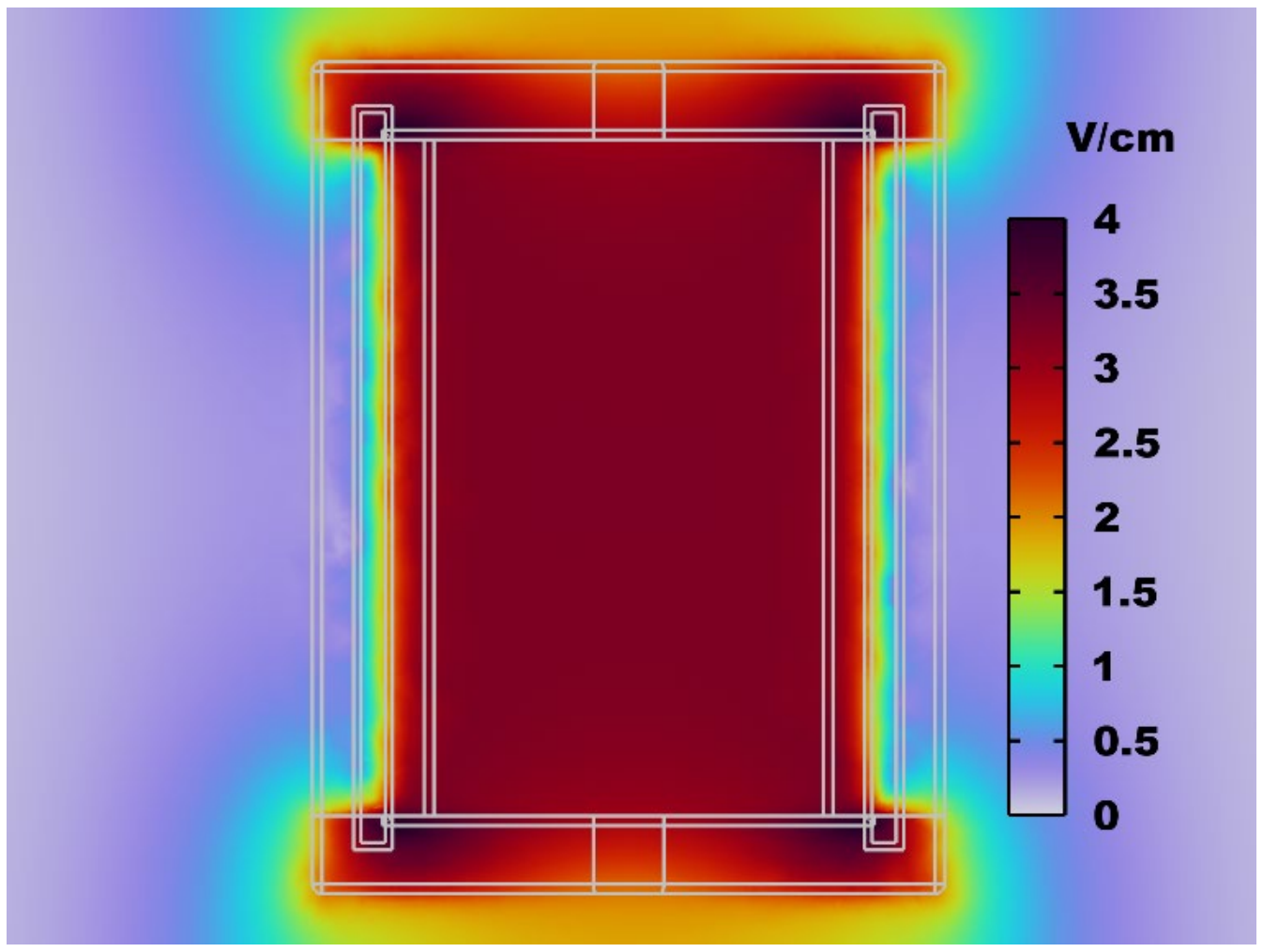

Fig. S2 Electric field distribution on a horizontal cross-sectional plane in the medium at cell level applying a potential of 3.27 V at the electrodes. The resulting electric field average intensity is 3.15 V/cm obtained from the FEM simulation of the model of the experimental setup for a frequency of 200 kHz.

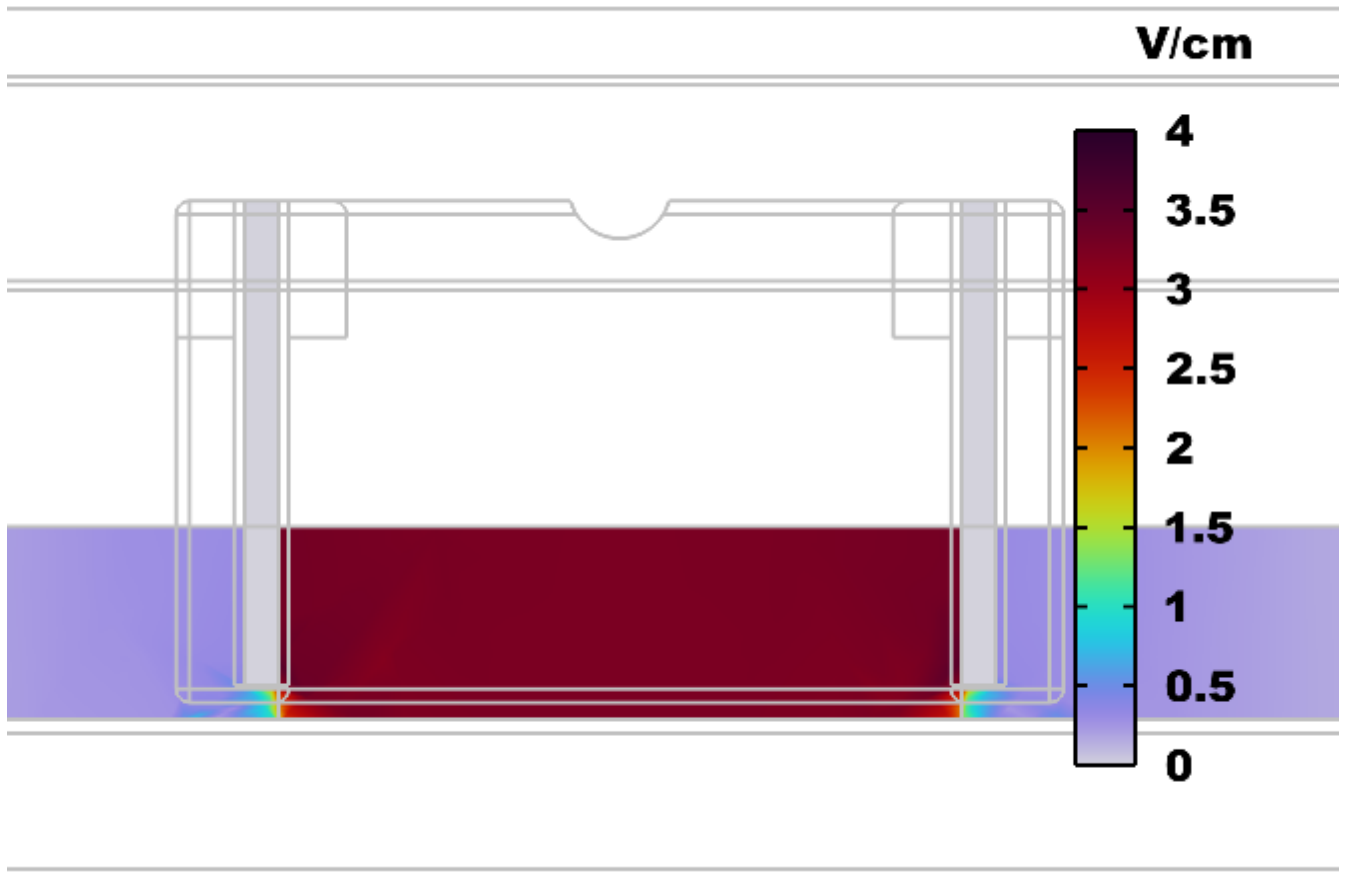

Fig. S3 Electric field distribution on a vertical cross-sectional plane at mid distance between the electrodes applying a potential of 3.27 V. The resulting electric field average intensity is 3.26 V/cm

obtained from the FEM simulation of the model of the experimental setup using electrical parameters for a frequency of 200 kHz. The gap between the electrodes and the bottom of the chamber is 0.5 mm.

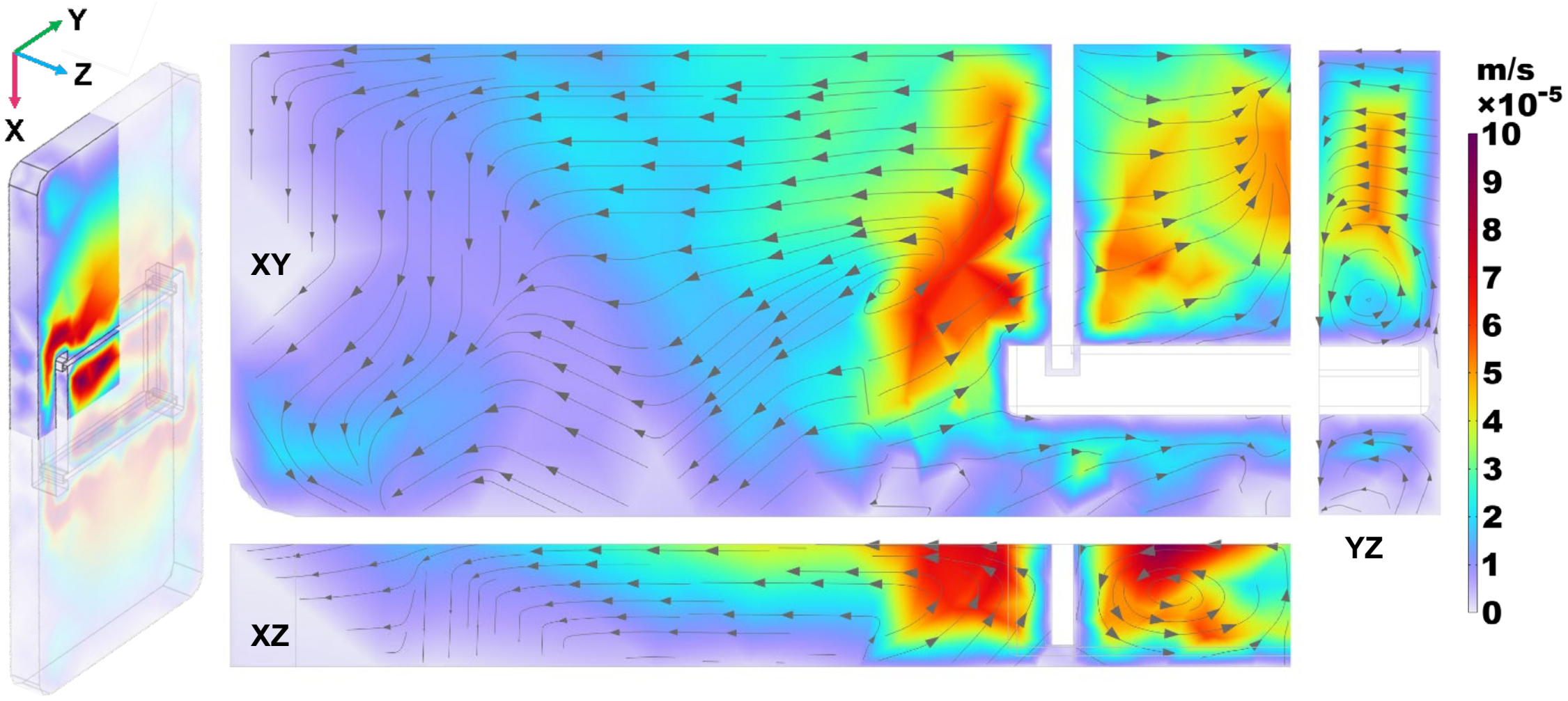

Fig. S4 Velocity field distribution on xy, yz and xz mid cut planes in the medium applying a potential of 3.27 V. The resulting convection loops in the medium are obtained from the FEM simulation of the model of the experimental setup using buoyancy-driven flow through the Boussinesq approximation.

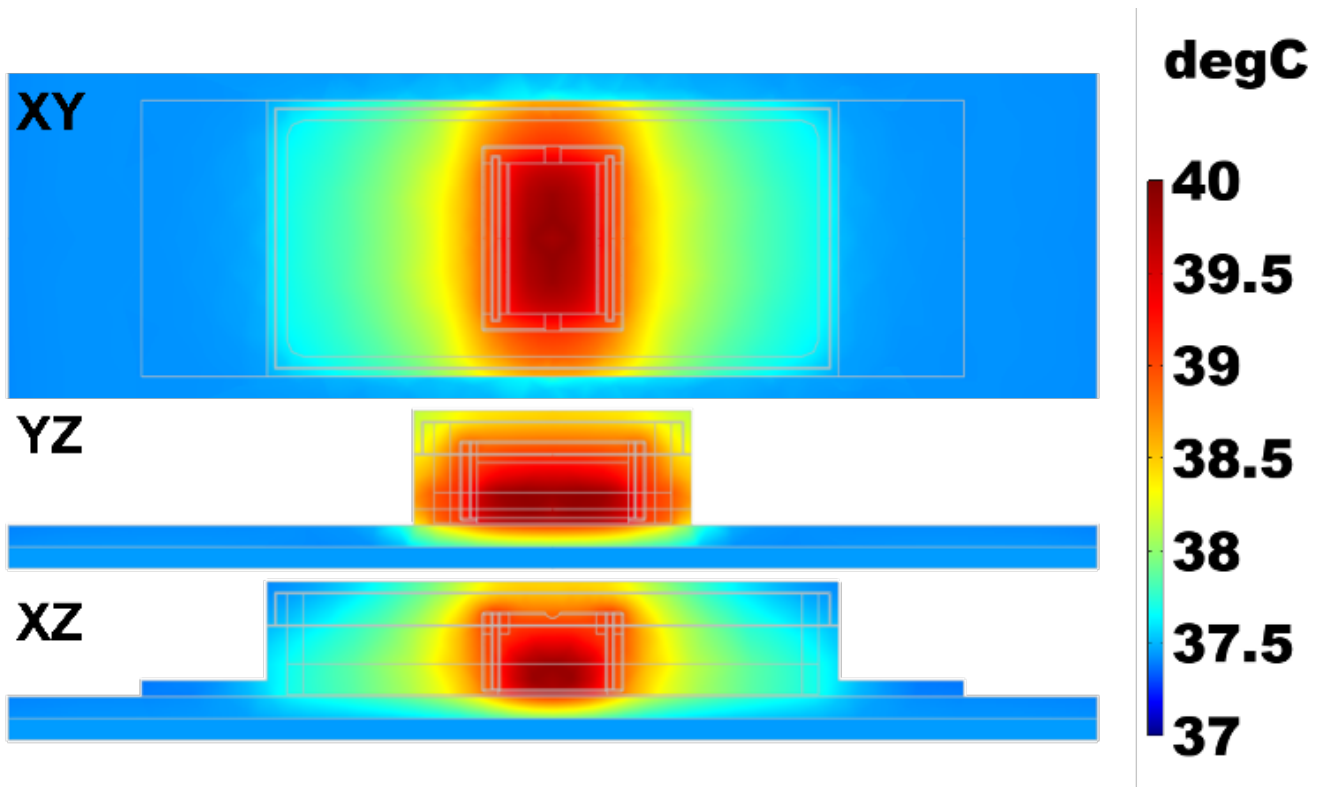

Fig. S5 Temperature distribution on xy, yz and xz mid cut planes applying a potential of 3.27 V. The resulting temperatures are obtained from the FEM simulation of the model of the experimental setup, showing noticeably higher temperatures in the center of the region within the electrodes.

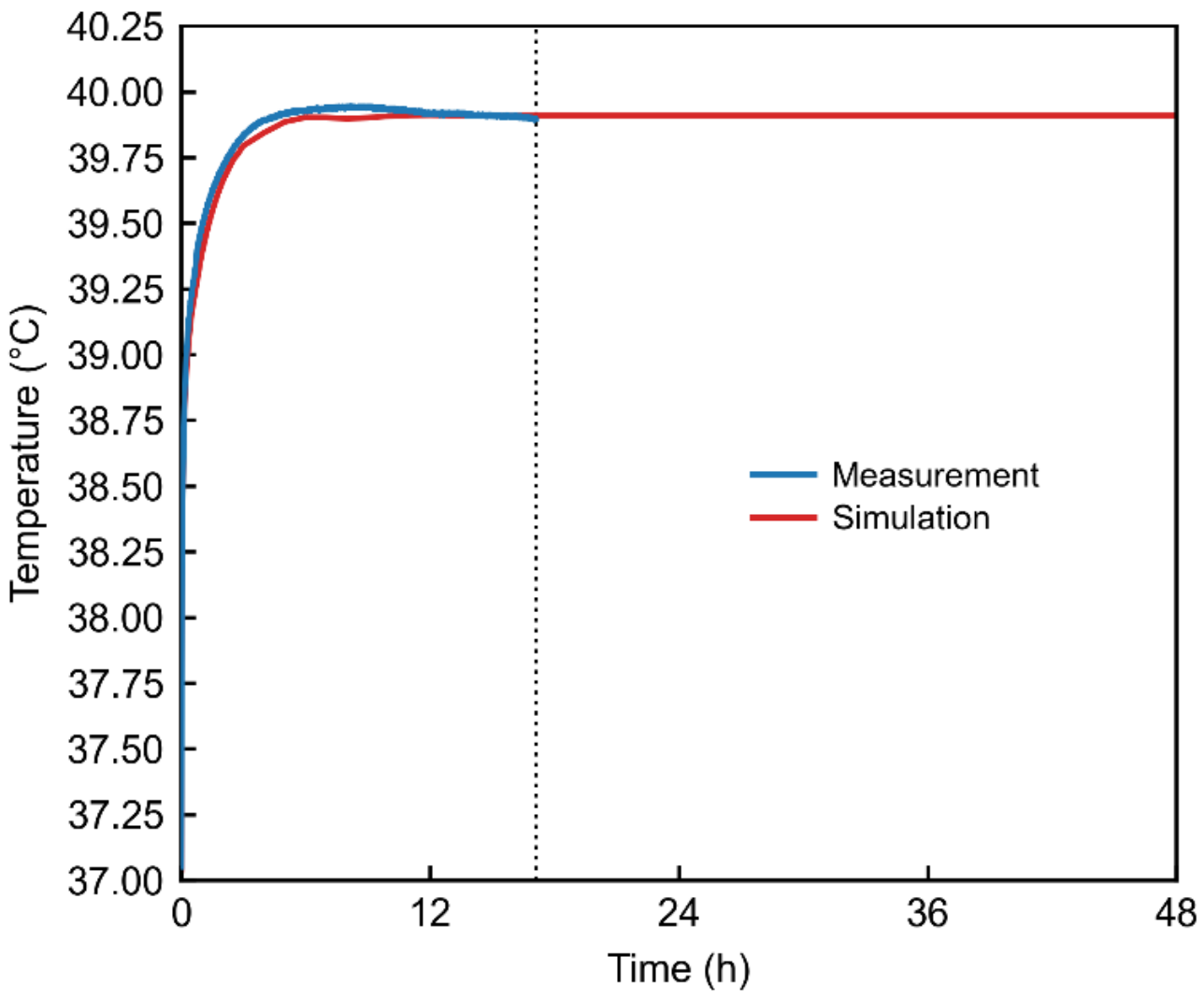

Fig. S6 Simulated (red) and experimental measurement (blue) of temperature evolution at a point located at mid height of the medium volume and center of the region within the electrodes during 3.27 V/cm 200 kHz electric field exposure. Simulation was run over 48 hours (experiment duration). Experimental measurements were performed with a thin fiber optic GaAs temperature sensor (THR-NS-116XX, FISO Technologies) and registered through a conditioner (SPC-HR, FISO Technologies) connected via USB to a computer using a chassis (EVO-SD-2, FISO Technologies). A small hole was opened in the chamber lid to slide the fiber optic in and locate the tip at the point of interest. Temperature measurements were acquired at a rate of 1 sample per second during approximately the first 17 hours of the experiment due to limitations of laboratory conditions.

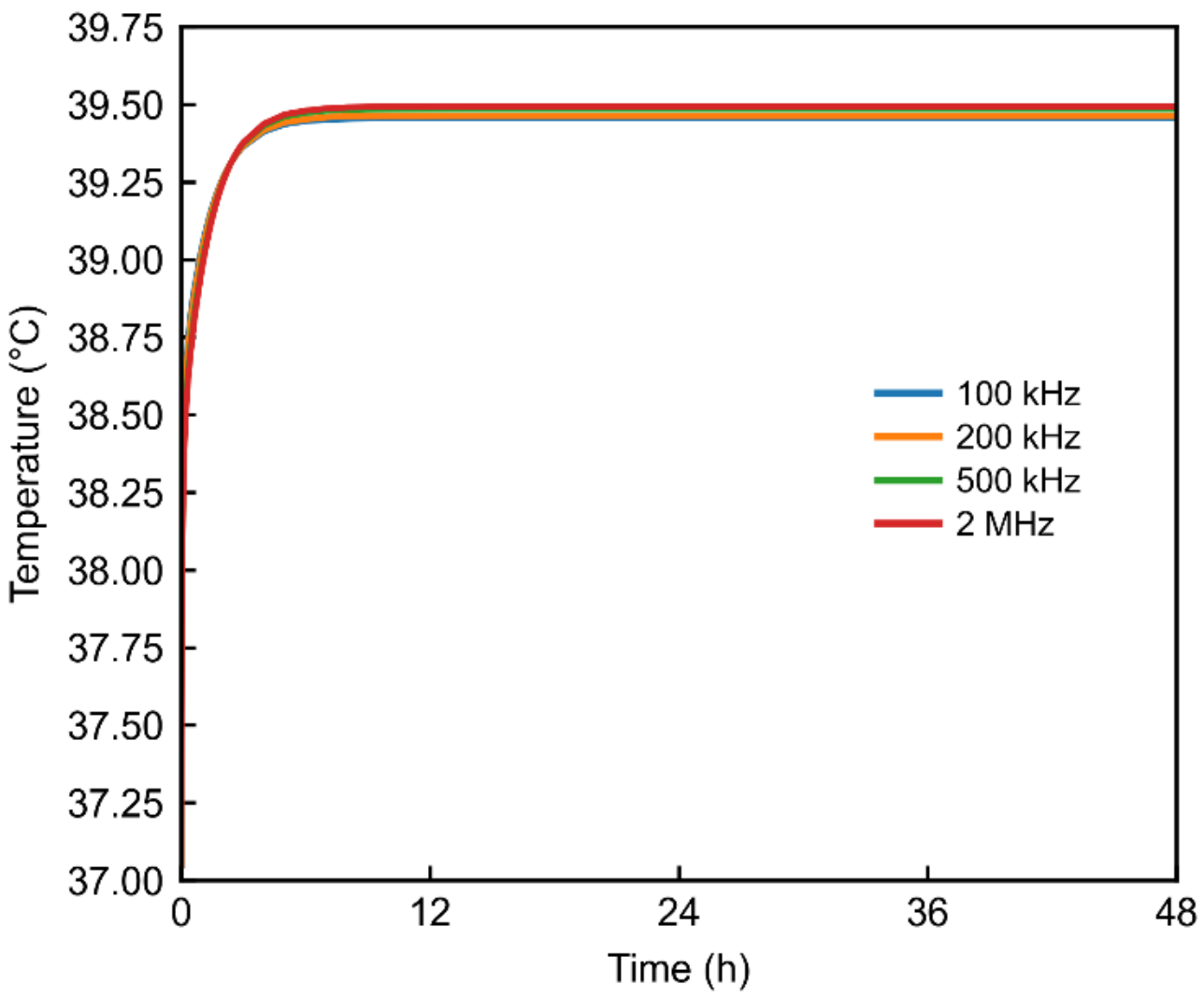

Fig. S7 Simulated temperature evolution at cell level over 48 hours during 3.27 V/cm electric field exposure at frequencies 100 kHz, 200 kHz, 500 kHz and 2 MHz.

## TABLE S4

## THERMAL-MANAGEMENT AND MEDIUM-REGULATION STRATEGIES REPORTED IN SELECTED *IN VITRO* TTFIELDS STUDIES

| Study or platform | Thermal-management strategy | Medium or evaporation consideration | Relevance to the present interpretation |
| --- | --- | --- | --- |
| Inovitro protocol [S15] | The culture dish was maintained near 37 °C in a refrigerated incubator, with clinically relevant field amplitudes obtained at ambient temperatures of approximately 18–30 °C. | Medium replacement every 24 h was recommended because treatment-associated temperature gradients can cause evaporation. | A maintained target temperature does not by itself define the complete thermal and physicochemical exposure. |
| Schlieper-Scherf et al. [S16] | Treated *inovitro* dishes were maintained at 37 °C in a cooling incubator set to 25 °C, whereas controls were maintained in a conventional incubator at 37 °C. | Treated and Control cultures experienced different surrounding air temperatures and heat-transfer conditions. | Temperature compensation may introduce environmental differences between exposed and Control cultures. |
| Tang et al. [S17] | TTFields-exposed U87 cells were maintained in an incubator set to 35 °C to compensate for heating, whereas the sham group was maintained at 37 °C. | Treatment and sham groups experienced different incubator environments and potentially different evaporation histories. | Similar culture temperatures do not necessarily imply equivalent heat flux or medium conditions. |
| Ravin et al. [S18] | An *in vitro* induction system incorporated thermal and osmotic regulation. | An *inovitro*-like refrigerated environment was estimated to cause approximately 0.2 mL of medium loss per day from a 35-mm dish, potentially creating time-varying hyperosmotic conditions. | Evaporation and osmolality are relevant confounders in long-duration in vitro TTFields experiments. |

The final column presents the relevance of each study to the interpretation of the present experiments rather than a conclusion stated directly by the cited authors. Differences in cell model, electrode configuration, field definition, exposure duration, and biological endpoint should also be considered.

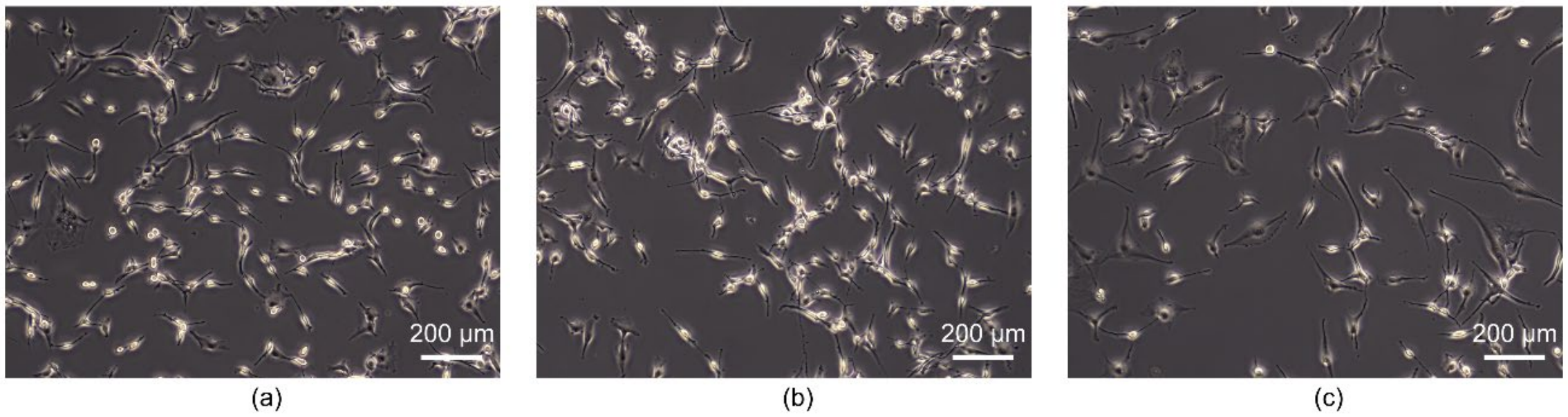

Fig. S8. Representative Day 3 phase-contrast images from the five-arm experiment for (a) Control, (b) 3.27 V/cm at 200 kHz clamped at 37 °C, and (c) non-clamped 3.27 V/cm at 200 kHz. Each panel shows a magnified crop corresponding to one-quarter of the original field of view, with a displayed area of 1620 × 1215 µm. Scale bars, 200 µm.

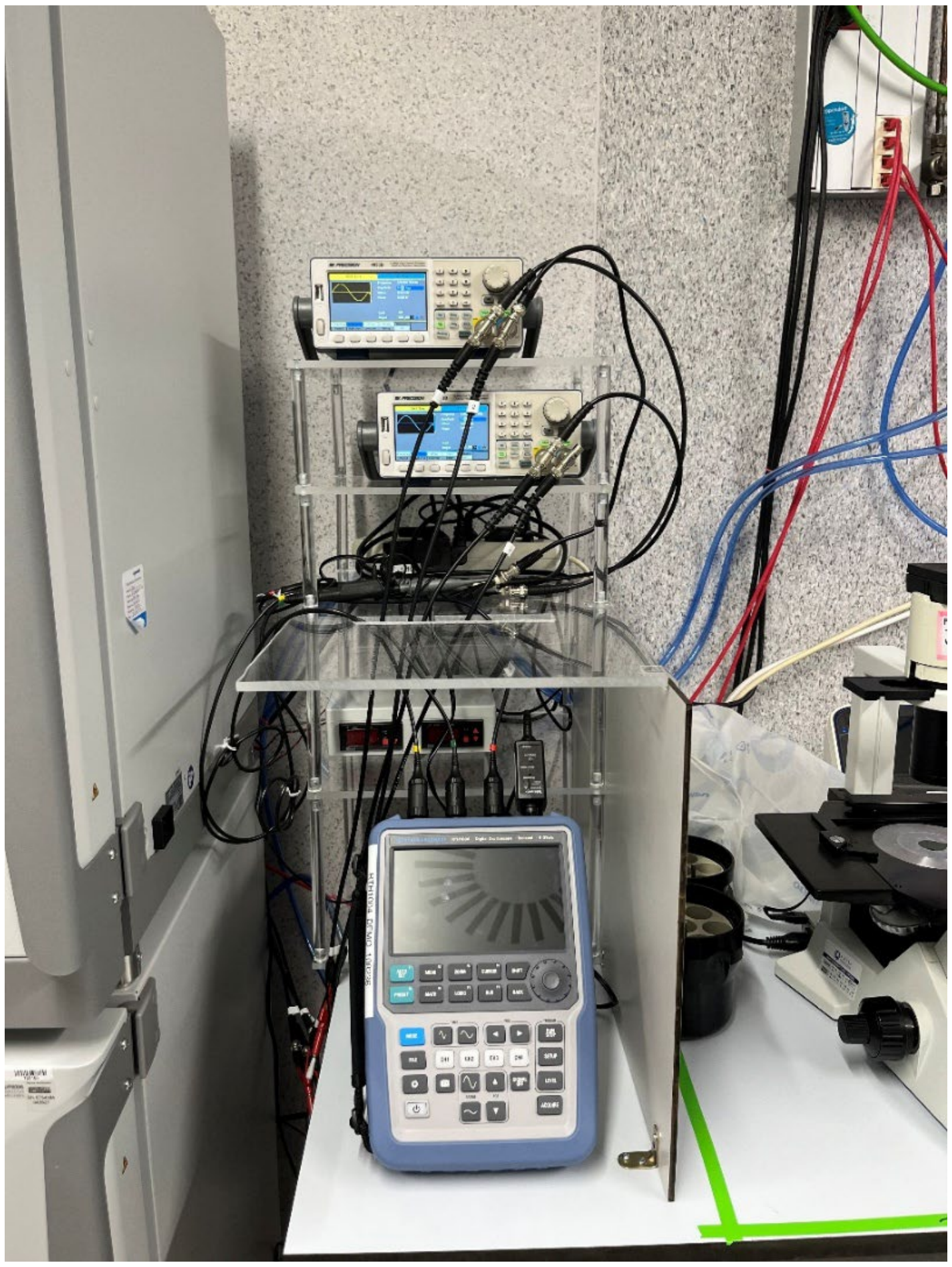

Fig. S9. External instrument rack used for TTFields generation, electrical monitoring, and temperature control.

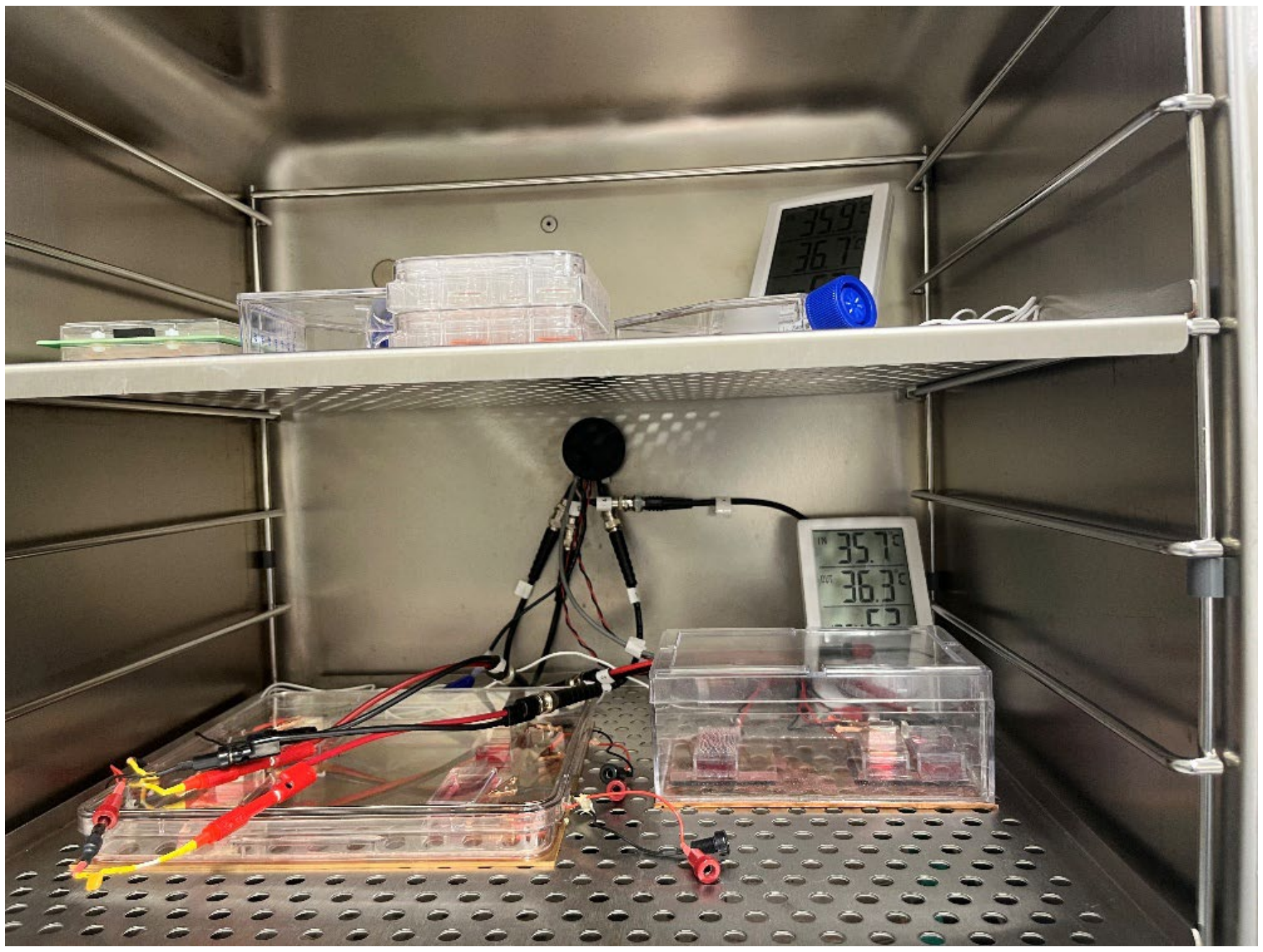

Fig. S10. Incubator configuration during the five-arm experiments. The reduced heat-dissipation treatment stage and cooling Peltier thermal platform are shown with the culture chambers and electrical connections in place.

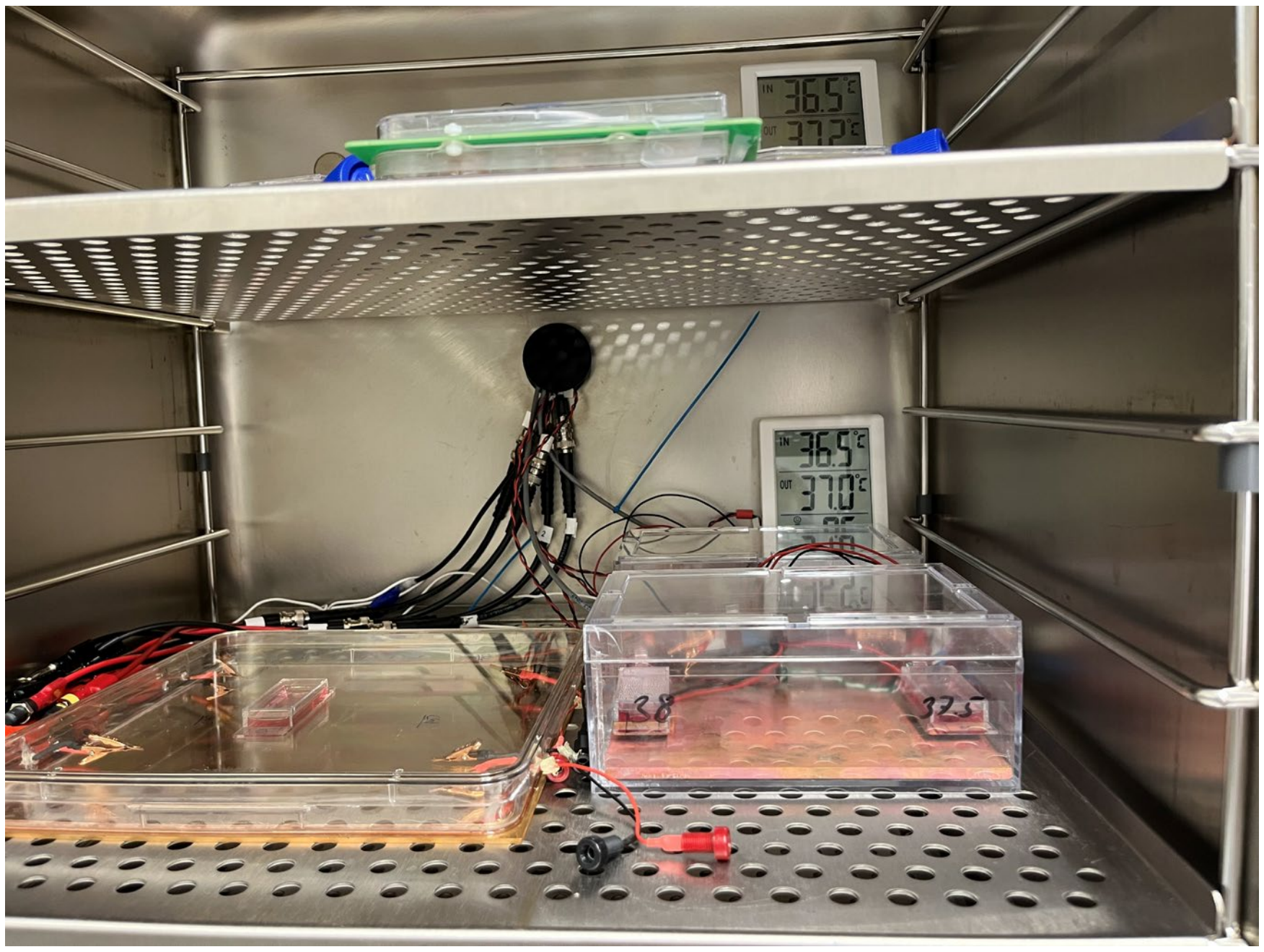

Fig. S11. Incubator configuration during the field-free temperature-gradient experiments. The reduced heat-dissipation treatment stage and two Peltier thermal-control platforms are shown with the culture chambers in place.

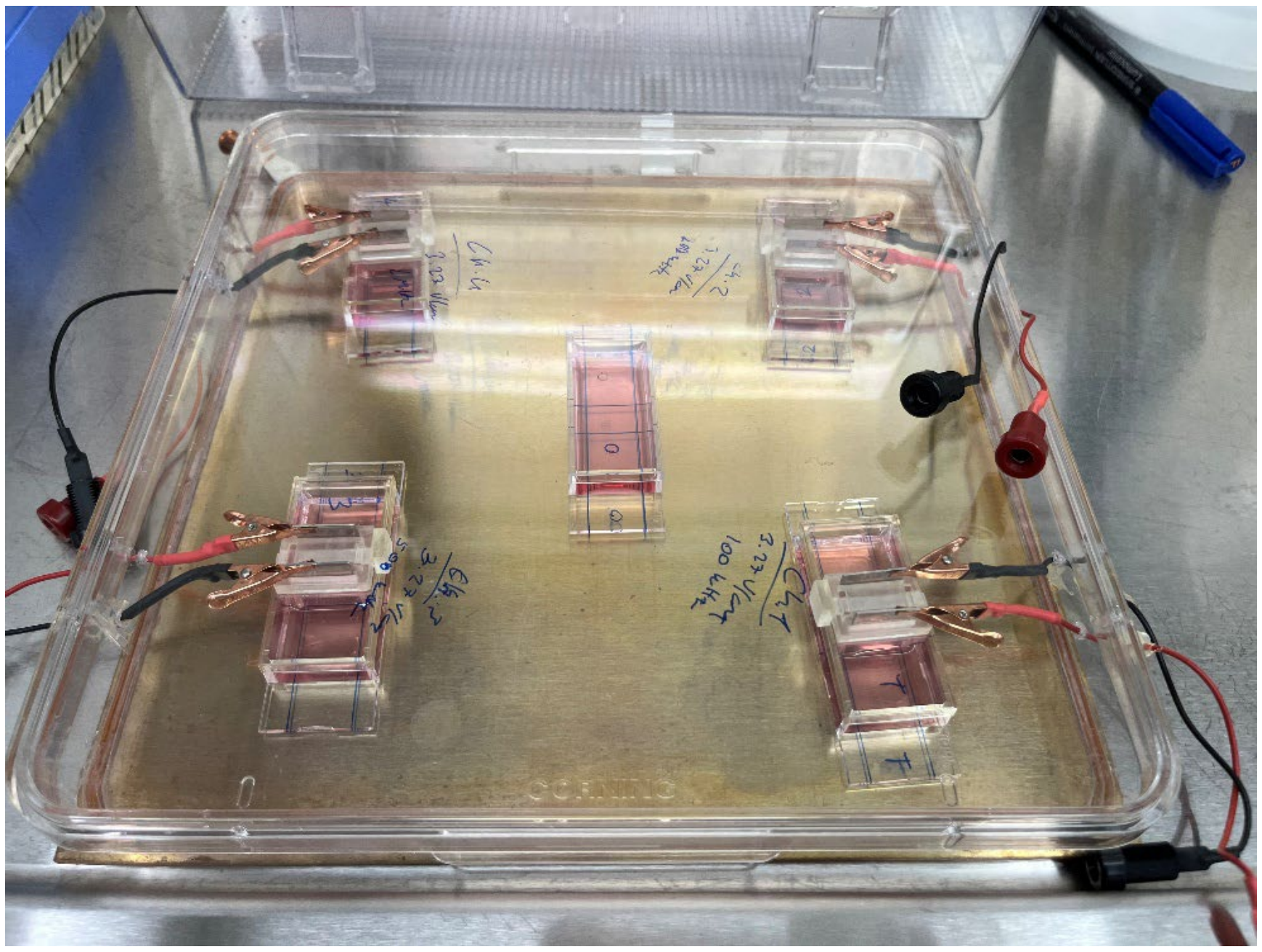

Fig. S12. Representative chamber arrangement for the frequency experiments before placement in the incubator. The central Control chamber and four TTFields chambers are shown on the reduced heat-dissipation treatment stage, with crocodile-clip connections to the electrodes. Chamber positions and electrode-integrated lids were rotated among independent experiments.

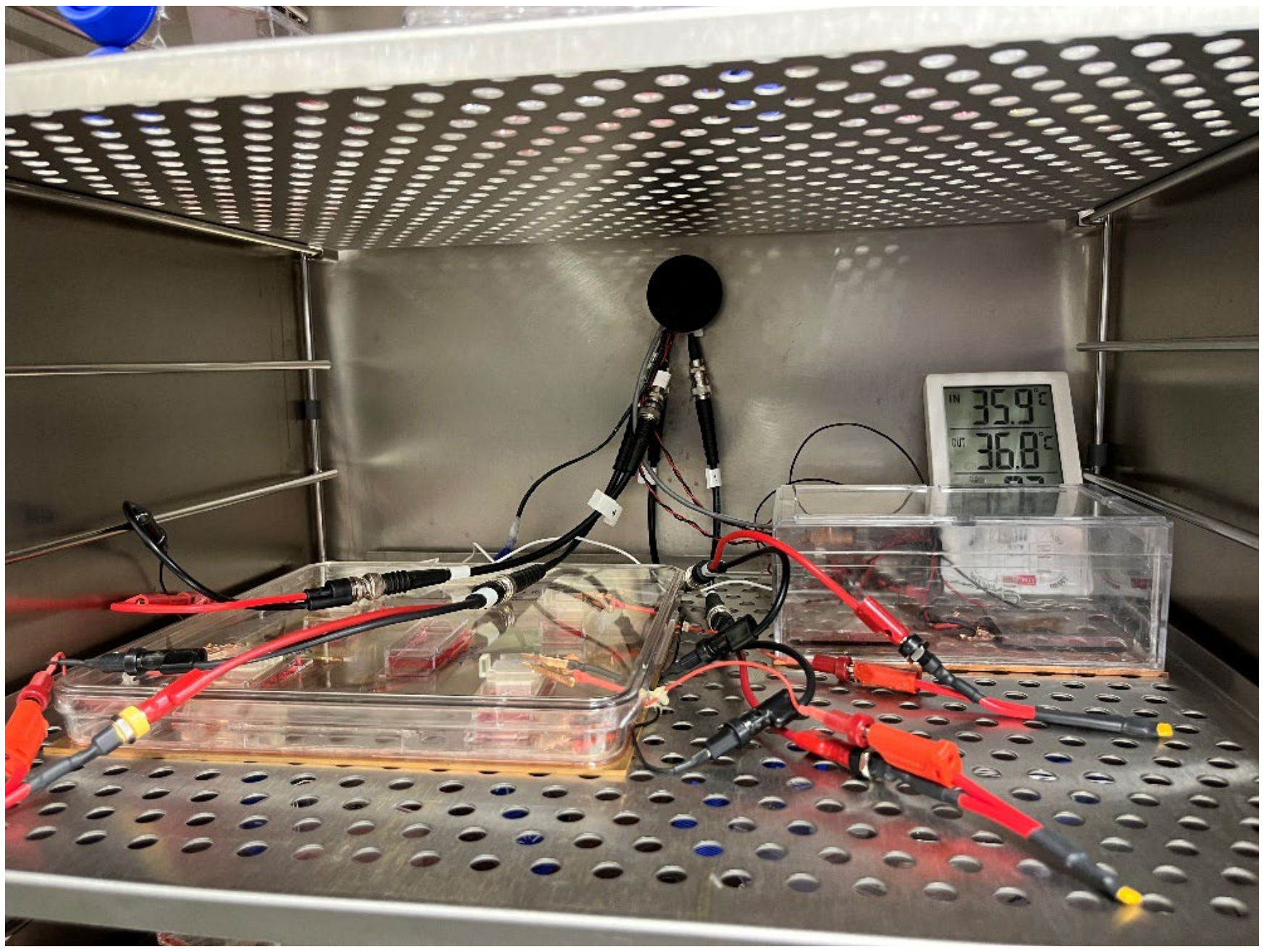

Fig. S13. Incubator configuration during the frequency experiments. The reduced heat-dissipation treatment stage containing the connected culture chambers is shown together with the unused Peltier thermal platform.

## Supplementary References

[S1] T. L. Bergman, A. S. Lavine, F. P. Incropera, and D. P. DeWitt, *Fundamentals of Heat and Mass Transfer*, 8th ed. Hoboken, NJ, USA: John Wiley & Sons, 2020.

[S2] Y. A. Çengel and A. J. Ghajar, *Heat and Mass Transfer: Fundamentals and Applications*, 6th ed. New York, NY, USA: McGraw-Hill, 2020.

[S3] S. Chanda *et al.*, “Non-intrusive measurement of thermal contact conductance at polymer-metal two dimensional annular interface,” *Heat Mass Transfer*, vol. 55, pp. 327–340, 2019, doi: 10.1007/s00231-018-2410-7.

[S4] C. Poon, “Measuring the density and viscosity of culture media for optimized computational fluid dynamics analysis of *in vitro* devices,” *J. Mech. Behav. Biomed. Mater.*, vol. 126, Art. no. 105024, Feb. 2022, doi: 10.1016/j.jmbbm.2021.105024.

[S5] E. W. Lemmon, I. H. Bell, M. L. Huber, and M. O. McLinden, “Thermophysical properties of fluid systems,” in *NIST Chemistry WebBook*, NIST Standard Reference Database Number 69, P. J. Linstrom and W. G. Mallard, Eds. Gaithersburg, MD, USA: National Institute of Standards and Technology, doi: 10.18434/T4D303.

[S6] Formlabs, “Electrical properties of selected Formlabs SLA resins,” White Paper, 2026. [Online]. Available: https://formlabs.com/support/Electrical-properties-of-selected-Formlabs-SLA-resins/

[S7] Formlabs, “Density of selected Formlabs SLA resins,” White Paper, 2026. [Online]. Available: https://formlabs.com/support/Density-of-selected-Formlabs-SLA-resins/

[S8] Formlabs, “Thermal properties of selected Formlabs SLA resins,” White Paper, 2026. [Online]. Available: https://formlabs.com/support/Electrical-properties-of-selected-Formlabs-SLA-resins/

[S9] Zeon Corporation, “Typical properties of ZEONEX® 480R high-performance optical cyclo olefin polymer,” Zeon Specialty Materials, Product Data Sheet, Rev. 4. [Online]. Available: https://zeon.co.jp. [Accessed: Aug. 7, 2026].

[S10] MatWeb Material Property Data, “Overview of materials for cyclo olefin polymer,” MatWeb LLC, Material GUID c47e16ad84a047798fc4d1f6172e48f7. [Online]. Available: https://www.matweb.com. [Accessed: Aug. 7, 2026].

[S11] UL Prospector, “Trinseo STYRON™ 2678 MED polystyrene resin technical data sheet,” UL LLC, Material ID 301599. [Online]. Available: https://ulprospector.com. [Accessed: Aug. 7, 2026].

[S12] MatWeb Material Property Data, “Overview of materials for polystyrene, transparent grade,” MatWeb LLC, Material GUID 873cf14a45b8416ab0d6f4e2fa24e61e. [Online]. Available: https://www.matweb.com. [Accessed: Aug. 7, 2026].

[S13] W. M. Haynes, Ed., *CRC Handbook of Chemistry and Physics*, 97th ed. Boca Raton, FL, USA: CRC Press, 2016.

[S14] P. T. Tsilingiris, “Thermophysical and transport properties of humid air at temperature range between 0 and 100 °C,” *Energy Convers. Manage.*, vol. 49, no. 5, pp. 1098–1110, May 2008, doi: 10.1016/j.enconman.2007.09.015.

[S15] Y. Porat *et al.*, “Determining the optimal inhibitory frequency for cancerous cells using Tumor Treating Fields (TTFields),” *J. Vis. Exp.*, no. 123, Art. no. e55820, 2017.

[S16] S. Schlieper-Scherf *et al.*, “Disrupting glioblastoma networks with tumor treating fields (TTFields) in in vitro models,” *J. Neurooncol.*, vol. 170, no. 1, pp. 139–151, 2024.

[S17] Y. Tang *et al.*, “Improving the efficiency of tumor treating fields delivery in tumor cell proliferation inhibition through conductive electrodes,” *Bioelectrochemistry*, vol. 170, Art. no. 109244, 2026.

[S18] R. Ravin *et al.*, “A novel in vitro device to deliver induced electromagnetic fields to cell and tissue cultures,” *Biophys. J.*, vol. 119, no. 12, pp. 2378–2390, 2020.